\documentclass[lettersize,journal]{IEEEtran}
\usepackage{amsmath, amssymb, amsfonts, amsthm, layout, mathtools, thmtools, bm}
\usepackage[nocompress]{cite}
\usepackage[hidelinks,colorlinks,allcolors=blue]{hyperref}
\usepackage{algorithm}
\usepackage[noend]{algpseudocode}
\usepackage{graphicx, subfigure}
\usepackage{array}
\usepackage{tabularx, multicol, multirow, booktabs}
\usepackage{textcomp}
\usepackage{xcolor}
\usepackage{stfloats}
\usepackage{url}
\usepackage{balance}
\makeatletter
\g@addto@macro\normalsize{%
  \setlength\abovedisplayskip{5pt plus 2pt minus 2pt}%
  \setlength\belowdisplayskip{5pt plus 2pt minus 2pt}%
  \setlength\abovedisplayshortskip{3pt plus 2pt}%
  \setlength\belowdisplayshortskip{3pt plus 2pt minus 1pt}}
\makeatother

\def \min{\operatornamewithlimits{min}}
\def \max{\operatornamewithlimits{max}}
\def \ln{\operatorname{ln}}
\def \log{\operatorname{log}}
\def \exp{\operatorname{exp}}

\def \Re{\operatorname{Re}}
\def \Im{\operatorname{Im}}

\def \beq  {\begin{equation}}
\def \eeq  {\end{equation}}
\def \beqi{\begin{IEEEeqnarray}{rcl}\IEEEyesnumber}
\def \eeqi{\end{IEEEeqnarray}}
\def \inum{\IEEEyessubnumber}

\def \bmat{\begin{bmatrix}}
\def \emat{\end{bmatrix}}
\def \bmats{\left[\begin{smallmatrix}}
\def \emats{\end{smallmatrix}\right]}
\def \bcase{\begin{cases}}
\def \ecase{\end{cases}}
\def \benum{\begin{enumerate}}
\def \eenum{\end{enumerate}}
\def \nonum { \nonumber}

\renewcommand{\eqref}[1]{(\ref{#1})}

\newcommand{\figref}[1]{{Fig.}~\ref{#1}}
\newcommand{\tabref}[1]{{Table}~\ref{#1}}
\newcommand{\secref}[1]{{Section}~\ref{#1}}
\newcommand{\appxref}[1]{{Appendix}~\ref{#1}}
\newcommand{\remref}[1]{{Remark}~\ref{#1}}

\algrenewcommand\alglinenumber[1]{\footnotesize #1} 

\newtheoremstyle{remarkcolon}{}{}{\normalfont}{}{\itshape}{:}{ }{} 
\theoremstyle{remarkcolon}
\newtheorem{remark}{Remark}

\begin{document}


\title{Decision-Feedback-Based Differential Space-Time Line Coding for Non-Constant Modulus Constellations}

\author{Han-Gyeol Lee,~\IEEEmembership{Graduate Student Member, IEEE}, Jingon Joung,~\IEEEmembership{Senior Member, IEEE}, and\\ Hamid Jafarkhani,~\IEEEmembership{Fellow, IEEE}
\thanks{H.-G. Lee and J. Joung are with the School of Electrical and Electronics Engineering, Chung-Ang University, Seoul 06974, South Korea (e-mail: \{forener; jgjoung\}@cau.ac.kr).}
\thanks{H. Jafarkhani is with the Department of Electrical Engineering and Computer Science, University of California, Irvine, Irvine, CA 92697 USA (e-mail: hamidj@uci.edu).}
}

\markboth{IEEE Transactions on Communications,~Vol.~00, No.~00, Month~2026}%
{H.-G. Lee \MakeLowercase{\textit{et al.}}: Decision-Feedback-Based Differential Space-Time Line Coding for Non-Constant Modulus Constellations}


\maketitle

\begin{abstract}
Differential space-time line coding (DSTLC) is a full spatial diversity technique for noncoherent communication with a single transmit antenna and multiple receive antennas. In DSTLC encoding, a power scaling factor for power normalization incurs amplitude ambiguity, limiting the use of non-constant modulus constellations. To address this limitation, this paper proposes a decision-feedback-based DSTLC scheme that estimates the power scaling factor from previously detected symbols at the receiver. The amplitude ambiguity can be resolved by using the estimated power scaling factor to compensate for power normalization at the receiver, and the proposed decision-feedback-based DSTLC scheme can use non-constant modulus constellations, including quadrature amplitude modulation. To evaluate the effect of error propagation on the performance, the approximate symbol error rate and mean error burst length are analyzed using a finite-state Markov model of the decision-feedback process. In addition, lower and upper bounds on the symbol error rate prove that the proposed scheme achieves full spatial diversity under quasi-static channels. The analyses show that the proposed scheme is robust against error propagation. Numerical results over time-varying channels verify the accuracy of the analyses and confirm that, for higher-order constellations, the proposed scheme can outperform conventional DSTLCs using phase-shift keying and amplitude and phase-shift keying, as well as differential space-time block coding using quadrature amplitude modulation.
\end{abstract}


\section{Introduction}\label{sec:Intro}
The growing demand for wireless connectivity is driving the large-scale deployment of wireless devices, for which low hardware cost and low power consumption are desirable \cite{HuLaZhHuZhCu20}. Therefore, resource-constrained wireless devices require reliable communication schemes with a limited number of antennas and low power consumption.

In coherent communication, the receiver (RX) uses channel state information (CSI) for symbol detection, and the transmitter (TX) sends pilot signals for CSI acquisition and tracking, which consumes transmit energy and time--frequency resources \cite{XuIsRaSuMaWaYaHa19}. In contrast, noncoherent communication performs symbol detection without explicit CSI, so that pilot transmission can be reduced or even omitted \cite{ChKuGuKuMa22}, which is attractive for resource-constrained devices \cite{NgCuMiMoGaSa26}. To reduce the performance gap from coherent communication, detector and constellation designs have been investigated, including chaos-based systems \cite{ChHuZeCaZhShKa25}, Grassmannian signaling \cite{CuAlBeSaTuPe23}, and differential modulation \cite{LoChGaDo22}.

In differential modulation, the TX conveys information through the changes in the transmitted symbols, and the RX detects these changes by comparing the current and previous received symbols \cite{XuIsRaSuMaWaYaHa19}. Since the previously received symbols serve as pilot signals, the RX can detect symbols in time-varying channels without CSI tracking. However, the noise in the previously received symbols increases the effective noise power \cite{HoSw00}, which severely degrades error performance under deep fading.


Spatial diversity techniques use multiple antennas to combat deep fading. To achieve the spatial diversity gain in differential modulation, differential unitary space-time modulation (DUSTM) was developed \cite{Hu00,HoSw00}. DUSTM multiplies an information-bearing unitary matrix by the previously transmitted block, and the RX performs maximum-likelihood (ML) detection over all candidate unitary matrices. Even with sphere- and lattice-decoding methods \cite{HaHo02}, the detection complexity of DUSTM can be high, particularly at higher modulation orders.

As an extension of space-time block coding (STBC) \cite{TaJaCa99} to noncoherent communication, differential STBC (DSTBC) was proposed by combining differential modulation and orthogonal space-time designs \cite{TaJa00,JaTa01}. Owing to the orthogonal space-time designs, DSTBC can achieve low-complexity detection regardless of modulation orders. The TX multiplies the orthogonal code matrix by the previously transmitted block to generate the current transmitted block. The RX detects the information symbols from two consecutive received blocks. Early DSTBC schemes considered constant modulus constellations, such as phase-shift keying (PSK), to ensure that the transmitted blocks are unitary matrices. However, the PSK constellation limits performance for large modulation orders.

To overcome the limitation of PSK, DSTBC was extended to non-constant modulus constellations. Specifically, amplitude and PSK (APSK) was investigated for DSTBC \cite{SoWaSuXi04}. Quadrature amplitude modulation (QAM) was introduced to DSTBC \cite{MeCh01} and further studied \cite{XuWaNgHa11} to improve error performance for large modulation orders. However, DSTBC necessitates at least two transmit antennas. This antenna requirement limits the applicability of DSTBC to resource-constrained wireless devices that typically use a single transmit antenna due to space and power constraints \cite{XuIsRaSuMaWaYaHa19}.

Space-time line coding (STLC) provides a basis for realizing noncoherent communication with a single transmit antenna and low-complexity detection. STLC, also known as the dual Alamouti code \cite{LiJa11}, is a symmetric counterpart to STBC \cite{Jo18}. Similar to the extension of STBC to DSTBC, differential STLC (DSTLC) was developed as a noncoherent extension of STLC. DSTLC supports transmission with a single transmit antenna without CSI at either the TX or the RX while achieving low-complexity detection and full spatial diversity gain \cite{LeJoJa26}. In \cite{JoAdYu24}, the DSTLC scheme was proposed to encode two PSK symbols into a transmitted block. The RX performs joint ML detection of these PSK symbols from two consecutive received blocks. A low-complexity detector was subsequently developed to alleviate the computational burden of the joint ML detection \cite{JoYu25a}. In \cite{LeJoJa26}, the bit error rate of DSTLC using $M$-PSK was analyzed over time-varying channels. A reconfigurable transceiver architecture for DSTBC and DSTLC was investigated by exploiting the structural symmetry between the two schemes to reduce hardware redundancy and implementation cost \cite{JoYu25b}. DSTLC using PSK was further studied for covert and secure communications \cite{JoChKiJeYu26} and for orthogonal frequency-division multiplexing \cite{ChLeAdLeJo26}.

To improve error performance for large modulation orders, DSTLC was extended to non-constant modulus constellations. Specifically, APSK constellations were designed for DSTLC \cite{Jo24}. DSTLC encoding applies a power scaling factor to the transmitted blocks to maintain a constant average transmit power. However, at the RX, the scaling factor removes amplitude differences between distinct transmitted symbols. To avoid this amplitude ambiguity, all APSK constellation points were assigned distinct phases. This assignment enables joint ML detection at the RX. Meanwhile, existing DSTLC studies have not addressed non-constant modulus constellations such as QAM, where points with different amplitudes can have the same phase values. Considering the widespread use of QAM in wireless standards \cite{RiRaPi21}, extending DSTLC to support such constellations is of practical importance.

To address the research gap, this paper proposes a decision-feedback (DF)-based DSTLC scheme for non-constant modulus constellations. Power normalization during DSTLC encoding can introduce amplitude ambiguity at the RX \cite{Jo24}. The proposed scheme uses the norm of the previously detected data block to resolve this ambiguity. Although DF-based amplitude tracking was introduced for DSTBC using non-constant modulus constellations in \cite{HwNaChTa03} and further incorporated into an improved detector derived from the ML metric \cite{ZhJa07}, its application to DSTLC differs in that a single transmit antenna is used and the amplitude ambiguity arises from the block-norm power normalization in DSTLC encoding. DF has also been widely used in differential detection, e.g., DF differential phase detection of $M$-ary differential PSK \cite{AdSa95} and DF differential detection of differential QAM \cite{XuNgHa16}, and finite-state Markov models have been used to characterize the dependence of errors in differential detection \cite{AnChCoMi06} and DF equalization \cite{ReAlZeNo01}. However, the effect of DF error propagation on the spatial diversity gain of differential space-time coding with non-constant modulus constellations has not been analytically characterized, even for DSTBC using QAM \cite{ZhJa07}. While the analysis in \cite{LeJoJa26} focused on the effect of channel variations on DSTLC using $M$-PSK, this paper quantifies the performance loss due to DF error propagation in DSTLC using $M$-QAM. The main contributions of this paper are summarized as follows:
\begin{itemize}
    \item \textbf{DF-based DSTLC scheme for non-constant modulus constellations:} In the proposed scheme, the RX estimates the power scaling factor from the norm of the previously detected data block. The RX uses this estimate to compensate for the amplitude changes caused by power normalization. This compensation resolves the amplitude ambiguity between constellation points with the same phase and different amplitudes.

    \item \textbf{Performance analysis:} With QAM selected for its widespread use, an approximate symbol error rate (SER) is derived using a finite-state Markov model of the DF process that considers the effect of previous erroneous symbol detection on subsequent symbol detection \cite{ReAlZeNo01}. Lower and upper bounds on the SER, which do not rely on the Markov approximation, prove that the proposed scheme achieves full spatial diversity under quasi-static channels despite DF error propagation. The mean error burst length is further derived to quantify the effect of error propagation. This analysis shows that, at high signal-to-noise ratios (SNRs), detection errors with DF persist for only a few consecutive data blocks on average, and the mechanism that terminates error propagation is identified.

    \item \textbf{Performance validation:} Numerical results for QAM transmission over time-varying channels verify the accuracy of the performance analyses. Furthermore, the results confirm that, for higher-order constellations, the proposed DF-based DSTLC using QAM can achieve lower SERs compared to DSTLCs using PSK and APSK and DSTBC using QAM.

\end{itemize}

This paper is organized as follows. \secref{sec:Model} describes the DSTLC system model, and \secref{sec:Prop_DSTLC} presents the proposed DF-based DSTLC scheme for non-constant modulus constellations. \secref{sec:anlaysis} derives the approximate SER for QAM and analyzes the robustness of the proposed scheme against error propagation. \secref{sec:Result} presents simulation results. Finally, \secref{sec:Conclusion} concludes the paper.

\textit{Notations:} Scalars, vectors, matrices, and sets are denoted by italic, boldface lower-case, boldface capital, and calligraphic capital letters, respectively, e.g., $x$, $\bm{x}$, $\bm{X}$, and $\mathcal{X}$. The sets of real and complex numbers are denoted by $\mathbb{R}$ and $\mathbb{C}$, respectively. Superscripts $T$, $H$, and $*$ denote transposition, Hermitian transposition, and complex conjugation, respectively. For a complex scalar $x$, operators $|x|$, $\Re\{x\}$, and $\Im\{x\}$ denote its absolute value, real part, and imaginary part, respectively. The operator $|\mathcal{X}|$ denotes the cardinality of a set $\mathcal{X}$, i.e., the number of elements in $\mathcal{X}$. For a vector $\bm{x}$ and a matrix $\bm{X}$, operators $\|\bm{x}\|$ and $\|\bm{X}\|_F$ denote the Euclidean norm and Frobenius norm, respectively. The notations $\bm{0}_m$ and $\bm{I}_m$ denote the $m$-dimensional all-zero vector and the $m \times m$ identity matrix, respectively. The notation $\mathcal{CN}(\bm{\mu},\bm{\Sigma})$ denotes the complex Gaussian distribution with mean $\bm{\mu}$ and covariance $\bm{\Sigma}$. The operators $\mathbb{E}\{\cdot\}$ and $\Pr(\cdot)$ denote expectation and probability, respectively. The $Q$-function is denoted by $Q(x)=\frac{1}{\sqrt{2\pi}}\int_x^\infty e^{-t^2/2}\,dt$.

\section{DSTLC Systems}\label{sec:Model}
A $1 \times K$ DSTLC system is considered, in which the TX equipped with a single antenna sends a frame to the RX with $K$ antennas. One frame consists of $2N+2$ transmitted symbols, which include two reference symbols for the initialization of differential encoding and $2N$ data symbols. At the TX, the $n$th data symbol block is given by $\bm{x}[n]=[x_1[n]\; x_2[n]]^T \in \mathbb{C}^{2 \times 1}$, where $x_1[n]$ and $x_2[n]$ are normalized to have unit average power, i.e., $\mathbb{E}\{|x_i[n]|^2\}=1$ for $i\in\{1,2\}$. This data block is differentially encoded to produce the $n$th DSTLC symbol block, i.e., $\bm{s}[n]=[s_1[n] \; s_2[n]]^T \in \mathbb{C}^{2 \times 1}$, for $n\in \{1, 2, \ldots, N\}$, as follows \cite{JoAdYu24}:
\begin{align} \label{eq:dstlc_enc}
    \bmat s_1[n] \\ s_2^*[n] \emat &=  \frac{1}{\beta[n-1]} \bm{S}[n-1]\bm{x}[n],
\end{align}
where $\bm{S}[n-1] = \bmats s_1[n-1] & s_2[n-1] \\ s_2^*[n-1] & -s_1^*[n-1] \emats \in \mathbb{C}^{2 \times 2}$, and $\beta[n-1]$ is a power scaling factor. For the initialization of the encoding at $n=0$, the reference signals are chosen as $s_i[0]=1$, $i \in \{1, 2\}$, such that $\|\bm{s}[0]\|^2=2$.\footnote{An arbitrary complex number with unit absolute value can be used for the initial reference signals.} Subsequently, the TX transmits $s_1[0],s_2[0],\ldots,s_1[n],s_2[n],\ldots,s_1[N]$, $s_2[N]$ sequentially over $2N+2$ symbol intervals.

The power scaling factor $\beta[n-1]>0$ is chosen to maintain unit average transmit power per symbol. The constant average transmit power can be sustained by constraining the average energy of the current encoded symbol block \cite{RaRa07}. Specifically, using \eqref{eq:dstlc_enc} and $\bm{S}^H[n-1]\bm{S}[n-1]=\|\bm{s}[n-1]\|^2\bm{I}_2$, the unit average transmit power condition can be expressed as
\beq \label{eq:unit_tx_power}
    \mathbb{E}\left\{\|\bm{s}[n]\|^2\mid\bm{s}[n-1]\right\} \!\!=\!\! \frac{\|\bm{s}[n-1]\|^2}{\beta^2[n-1]}\mathbb{E}\left\{\|\bm{x}[n]\|^2\right\} \!\!=\! 2.~~~~
\eeq
The current data block $\bm{x}[n]$ has average energy $\mathbb{E}\{\|\bm{x}[n]\|^2\}=2$, independently of the previously encoded block $\bm{s}[n-1]$. Therefore, choosing $\beta[n-1]=\|\bm{s}[n-1]\|$ satisfies the unit average transmit power condition in \eqref{eq:unit_tx_power}. With this scaling factor, taking the squared norm of $\bm{s}[n]$ yields $\|\bm{s}[n]\|^2 = \|\bm{x}[n]\|^2$. Consequently, for $n=2,\ldots,N$, the scaling factor for unit average transmit power is obtained as
\beq \label{eq:power_scale}
    \beta[n-1]=\|\bm{s}[n-1]\|=\|\bm{x}[n-1]\|.
\eeq
The scaling factor of the reference block is given by $\beta[0]=\|\bm{s}[0]\|=\sqrt{2}$.

The $n$th received signal vector $\bm{r}_{i}[n] \in \mathbb{C}^{K \times 1}$ for the transmission of $s_i[n]$ is written  as
\beq\label{eq:rx_signal}
    \bm{r}_i[n] = \left[r_{1i}[n] \; r_{2i}[n] \; \ldots \; r_{Ki}[n]\right]^T= \bm{h}_i[n]s_i[n]+\bm{z}_i[n],
\eeq
where $\bm{h}_i[n] = [h_{1i}[n] \, \ldots \, h_{Ki}[n]]^T \in \mathbb{C}^{K \times 1}$ is the channel vector with $h_{ki}[n]$ denoting the channel coefficient between the transmit antenna and the $k$th receive antenna in the $i$th symbol interval of the $n$th DSTLC block, and $\bm{z}_i[n] = [z_{1i}[n] \, \ldots \, z_{Ki}[n]]^T \in \mathbb{C}^{K \times 1}$ is the noise vector with $z_{ki}[n]\sim\mathcal{CN}(0,\sigma^{2})$ for the noise power $\sigma^2$. With unit average transmit power per symbol and noise power $\sigma^2$, the system SNR is defined as
\beq \label{eq:system_snr}
    \zeta \triangleq \frac{1}{\sigma^2}.
\eeq

As widely adopted in differential space-time coding studies \cite{JoYu25a}, a quasi-static channel over four consecutive symbol intervals is assumed, i.e.,
\beq \label{eq:quasi_static}
    \bm{h}_2[n] \simeq \bm{h}_1[n] \simeq \bm{h}_2[n-1] \simeq \bm{h}_1[n-1].
\eeq
This assumption is used for the RX design and the performance analysis.\footnote{The detailed analysis of the effect of time-varying channels on the performance of DSTLC is provided in \cite{LeJoJa26}. The effect of the channel variations neglected in \eqref{eq:quasi_static} is discussed in \remref{rem:floor}.} However, in practice, the channel coefficients can vary within the four consecutive symbol intervals. To capture such variations, which the quasi-static model neglects, the time-varying fading channels are modeled by the following first-order Gauss--Markov process \cite{JoAdYu24}
\beqi \label{eq:channel_model}
    \bm{h}_{1}[n]&=& \eta \bm{h}_{2}[n-1] + \sqrt{1-\eta^2}\bm{w}_{1}[n], \inum\\
    \bm{h}_{2}[n]&=& \eta \bm{h}_{1}[n] + \sqrt{1-\eta^2}\bm{w}_{2}[n], \inum
\eeqi
where $\eta \in (0, 1]$ is the fading correlation coefficient and $\bm{w}_{i}[n]\sim\mathcal{CN}(\bm{0}_K,\bm{I}_K)$ denotes the channel innovation vector for $i=1,2$. Based on Clarke's model, $\eta$ is given by $J_0(2\pi f_d T_s)$, where $J_0(\cdot)$ denotes the zeroth-order Bessel function of the first kind, $f_d = v/\lambda$ is the maximum Doppler frequency, with $\lambda$ denoting the carrier wavelength and $v$ being the maximum relative speed between the TX and the RX, and $T_s$ is the symbol duration.

In the performance analysis, the conditional detection probabilities for each data block are evaluated under the quasi-static channel assumption in \eqref{eq:quasi_static}, whereas the correlation between the received SNRs of different DSTLC blocks is determined from \eqref{eq:channel_model}. In the simulations, the channel coefficients are updated at every symbol interval based on \eqref{eq:channel_model}. As shown in \secref{sec:Result}, the proposed DF-based DSTLC achieves reliable communication over time-varying channels.

A received signal matrix is constructed by placing the received signal vectors in \eqref{eq:rx_signal} side by side, and it can be approximated under the quasi-static channel assumption as follows:
\beq \label{eq:rx_matrix}
    \bm{R}[n] \!\triangleq\! \bmat \bm{r}_{1}[n] & \bm{r}_{2}[n] \emat \!\overset{\eqref{eq:quasi_static}}{\simeq}\! \bm{h}[n-1]\bm{s}^{T}[n] + \bm{Z}[n] \in \mathbb{C}^{K \times 2},
\eeq
where subscripts $1$ and $2$ of the channel vector $\bm{h}[n-1]$ are omitted for notational convenience and $\bm{Z}[n]=[\bm{z}_1[n] \, \bm{z}_2[n]] \in \mathbb{C}^{K \times 2}$ denotes the noise matrix. Because $\bm{s}^T[n]=\bm{s}^T[n-1]\bm{X}[n]/\beta[n-1]$ with $\bm{X}[n] = \bmats x_1[n] & -x_2^{*}[n] \\ x_2[n] & x_1^{*}[n] \emats \in \mathbb{C}^{2 \times 2}$ from \eqref{eq:dstlc_enc} and $\bm{h}[n-1]\bm{s}^T[n-1] \simeq \bm{R}[n-1]-\bm{Z}[n-1]$ from the approximation in \eqref{eq:rx_matrix}, the received signal matrix further reduces to
\begin{align} \label{eq:rx_matrix_recur}
    \bm{R}[n] &\overset{\eqref{eq:dstlc_enc}}{\simeq} \frac{1}{\beta[n-1]}\bm{h}[n-1]\bm{s}^{T}[n-1]\bm{X}[n] + \bm{Z}[n] \nonum \\
    &\overset{\eqref{eq:rx_matrix}}{\simeq} \frac{1}{\beta[n-1]}(\bm{R}[n-1]-\bm{Z}[n-1])\bm{X}[n] + \bm{Z}[n] \nonum \\
    &= \frac{1}{\beta[n-1]}\bm{R}[n-1]\bm{X}[n] + \check{\bm{Z}}[n] \in \mathbb{C}^{K \times 2},
\end{align}
where the noise matrix is written as
\begin{align} \label{eq:eff_noise_mat}
    \check{\bm{Z}}[n] &\triangleq \bmat \check{\bm{z}}_1[n] & \check{\bm{z}}_2[n] \emat \nonum \\
    &= \bm{Z}[n] - \frac{1}{\beta[n-1]}\bm{Z}[n-1]\bm{X}[n] \in \mathbb{C}^{K \times 2}.
\end{align}

From \eqref{eq:rx_matrix_recur}, stacking the received signal vectors yields the following approximation \cite{JoChKiJeYu26}:
\beq\label{eq:rx_stack}
    \bmat \bm{r}_1[n] \\ \bm{r}_2^*[n]\emat \simeq \frac{1}{\beta[n-1]} \bm{R}_{e}[n-1]\bm{x}[n] + \breve{\bm{z}}[n] \in \mathbb{C}^{2K \times 1},
\eeq
where the effective channel matrix is
\beq \label{eq:eff_chan_mat}
    \bm{R}_e[n-1]= \bmat \bm{r}_1[n-1] & \bm{r}_2[n-1] \\ \bm{r}_2^*[n-1] & -\bm{r}_1^*[n-1]\emat \in \mathbb{C}^{2K \times 2},
\eeq
and $\breve{\bm{z}}[n]=\bmats\check{\bm{z}}_1^T[n] & \check{\bm{z}}_2^H[n] \emats^T \in \mathbb{C}^{2K \times 1}$. The orthogonality of the effective channel matrix, i.e., $\bm{R}_e^{H}[n-1]\bm{R}_e[n-1] = 0.5\|\bm{R}_e[n-1]\|_{F}^{2}\bm{I}_{2}$, allows an estimate of $\bm{x}[n]$, denoted by $\breve{\bm x}[n]\in \mathbb{C}^{2 \times 1}$, as follows:
\beqi\label{eq:rx_combining}
    \breve{\bm x}[n] &=& \bm{R}_e^{H}[n-1]\bmats \bm{r}_1[n] \\ \bm{r}_2^*[n]\emats \nonum\\
    &\simeq& \frac{\|\bm{R}_e[n-1]\|_{F}^{2}}{2\beta[n-1]}\bm{x}[n] + \bm{R}_e^{H}[n-1]\breve{\bm{z}}[n].
\eeqi
For the PSK symbols of $\bm{x}[n]$, the RX can obtain the detected symbols $\hat{\bm x}[n] \triangleq [\hat{x}_1[n]\ \hat{x}_2[n]]^T \in \mathbb{C}^{2\times1}$ from $\breve{\bm x}[n]$ in \eqref{eq:rx_combining} using ML detection without additional information \cite{JoAdYu24}. However, the RX must know the power scaling factor $\beta[n-1]$ for symbols from non-constant modulus constellations.

\section{Proposed DF-Based DSTLC for Non-Constant Modulus Constellations} \label{sec:Prop_DSTLC}
In this section, a DF-based DSTLC scheme is proposed for non-constant modulus constellations. The conditional distribution of the block estimate is then derived for the performance analysis in \secref{sec:anlaysis}.

\subsection{DF-Based DSTLC} \label{ssec:DF_DSTLC}
If $\bm{x}[n]$ in \eqref{eq:rx_combining} consists of symbols from a non-constant modulus constellation, the RX requires the power scaling factor $\beta[n-1]$ for accurate detection. To this end, the RX estimates $\beta[n-1]$ using the previously detected symbols. Specifically, from \eqref{eq:power_scale}, the estimate of $\beta[n-1]$ can be obtained using DF as
\beq\label{eq:power_scale_est}
    \hat{\beta}[n-1] = \|\hat{\bm{x}}[n-1]\|,
\eeq
where $\hat{\bm{x}}[n-1]$ denotes the detected data symbol block corresponding to $\bm{x}[n-1]$. For the first data symbol block, the RX uses the known scaling factor $\hat{\beta}[0] = \beta[0] = \sqrt{2}$.

\begin{figure*}[t!]
    \centering
    \includegraphics[width=0.95\textwidth]{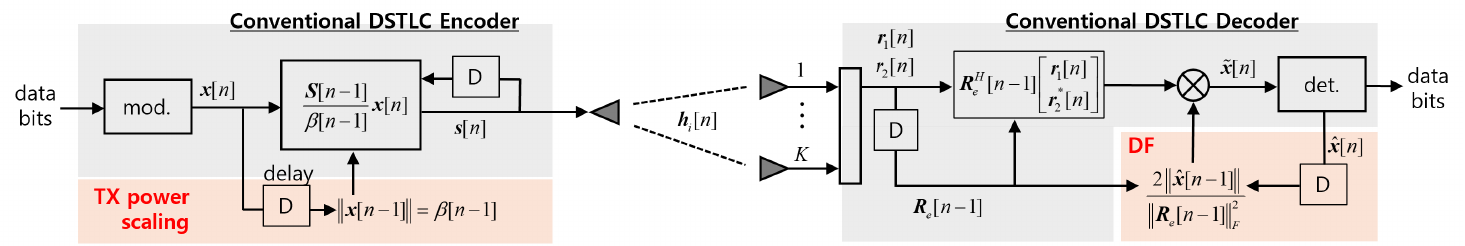}
    \caption{Proposed DF-based DSTLC for non-constant modulus constellations, where a single-antenna TX transmits DSTLC symbols to an RX with $K$ antennas.}
    \label{fig:system}
\end{figure*}

The RX multiplies $\breve{\bm{x}}[n]$ in \eqref{eq:rx_combining} by $\frac{2\hat{\beta}[n-1]}{\|\bm{R}_e[n-1]\|_{F}^{2}}$ to obtain the estimate of the $n$th data block, denoted by $\tilde{\bm{x}}[n]$, as follows:
\beqi\label{eq:block_est}
    \tilde{\bm{x}}[n] &=& \frac{2 \hat{\beta}[n-1]}{\|\bm{R}_e[n-1]\|_F^2} \breve{\bm{x}}[n] \nonum\\
    &\overset{\eqref{eq:rx_combining},\eqref{eq:power_scale_est}}{\simeq}&\frac{\hat{\beta}[n-1]}{\beta[n-1]}\bm{x}[n] + \tilde{\bm{z}}[n]\nonum\\
    & \overset{(a)}{=} &\bm{x}[n] + \tilde{\bm{z}}[n],~n=1,\ldots,N,
\eeqi
where $(a)$ holds if $\hat{\beta}[n-1]=\beta[n-1]$, e.g., when the symbols are correctly detected in the $(n-1)$th block. Here, the effective noise vector is written as
\beq \label{eq:eff_noise_vec}
    \tilde{\bm{z}}[n]=\frac{2\hat{\beta}[n-1]}{\|\bm{R}_e[n-1]\|_{F}^{2}}\bm{R}_e^{H}[n-1]\breve{\bm{z}}[n] \in \mathbb{C}^{2 \times 1}.
\eeq
The RX can obtain $\hat{\bm{x}}[n]$ by mapping each symbol estimate to the nearest constellation point. The proposed DF-based DSTLC system is illustrated in \figref{fig:system}.

\subsection{Conditional Distribution of Block Estimate} \label{ssec:eff_noise_approx}
The conditional distribution of the block estimate $\tilde{\bm{x}}[n]$ in \eqref{eq:block_est} is derived for subsequent performance analyses. Let $\bm{z}[n]=[\bm{z}_1^T[n]\ \bm{z}_2^H[n]]^T\in\mathbb{C}^{2K\times1}$ denote the stacked noise vector of the $n$th block. From \eqref{eq:eff_noise_mat}, $\breve{\bm{z}}[n]$ in \eqref{eq:rx_stack} is rewritten as
\beq \label{eq:stacked_noise}
    \breve{\bm{z}}[n]=\bm{z}[n]-\frac{\bm{Z}_e[n-1]\bm{x}[n]}{\beta[n-1]},
\eeq
where $\bm{Z}_e[n-1]$ is the noise component of the effective channel matrix $\bm{R}_e[n-1]$ and is given by
\beq \label{eq:eff_chan_noise}
    \bm{Z}_e[n-1]=\bmat \bm{z}_1[n-1] & \bm{z}_2[n-1] \\ \bm{z}_2^*[n-1] & -\bm{z}_1^*[n-1] \emat \in \mathbb{C}^{2K\times2}.
\eeq
The result in \eqref{eq:stacked_noise} shows that the effective noise term of the $n$th block $\breve{\bm{z}}[n]$ is associated with the $(n-1)$th noise term $\bm{Z}_e[n-1]$. Therefore, the $n$th block detection depends on the current and previous noise terms.

Under the quasi-static channel approximation in \eqref{eq:quasi_static}, substituting \eqref{eq:stacked_noise} into \eqref{eq:eff_noise_vec} gives the block estimate in \eqref{eq:block_est} as
\beq \label{eq:block_est_split}
    \tilde{\bm{x}}[n] \overset{\eqref{eq:quasi_static}}{\simeq}\bm{\mu}[n]+\frac{\hat{\beta}[n-1]}{G[n-1]}\bm{R}_e^H[n-1]\bm{z}[n],
\eeq
where $G[n-1]\triangleq\|\bm{R}_e[n-1]\|_F^2/2$. For given $\bm{s}[n-1]$, $\bm{h}[n-1]$, $\bm{Z}_e[n-1]$, $\bm{x}[n]$, and $\hat{\beta}[n-1]$, only $\bm{z}[n]$ is random on the right-hand side of \eqref{eq:block_est_split}. Since $\bm{z}[n]$ has zero mean, averaging $\tilde{\bm{x}}[n]$ over $\bm{z}[n]$  yields the conditional mean of the block estimate
\beq \label{eq:block_est_mean}
    \bm{\mu}[n]=\frac{\hat{\beta}[n-1]}{\beta[n-1]}\left(\bm{x}[n]-\frac{\bm{R}_e^H[n-1]\bm{Z}_e[n-1]\bm{x}[n]}{G[n-1]}\right).
\eeq
The second term in \eqref{eq:block_est_split} is a zero-mean complex Gaussian random vector because it is a linear transformation of $\bm{z}[n] \sim \mathcal{CN}(\bm{0}_{2K},\sigma^2\bm{I}_{2K})$. From $\bm{R}_e^H[n-1]\bm{R}_e[n-1]=G[n-1]\bm{I}_2$, the conditional covariance of $\tilde{\bm{x}}[n]$ is $\varsigma^2[n]\bm{I}_2$, where
\beq \label{eq:block_est_var}
    \varsigma^2[n]=\frac{\hat{\beta}^2[n-1]\sigma^2}{G[n-1]}.
\eeq
Therefore, the conditional distribution of the block estimate is given by
\beq \label{eq:block_est_dist}
    \tilde{\bm{x}}[n]\sim\mathcal{CN}\left(\bm{\mu}[n],\varsigma^2[n]\bm{I}_2\right).
\eeq

\section{Performance Analysis} \label{sec:anlaysis}
In this section, the effect of error propagation on the performance of the proposed DF-based DSTLC scheme is analyzed. Since the performance depends on the constellation, the analysis considers square QAM, which is widely used in wireless standards \cite{RiRaPi21}. As shown in \eqref{eq:block_est}, the ratio $\hat{\beta}[n-1]/\beta[n-1]$ scales $\bm{x}[n]$ in the block estimate. Therefore, a symbol detection error in the $(n-1)$th block can affect detection in the $n$th block if $\hat{\beta}[n-1] \neq \beta[n-1]$. To model this dependence, \secref{ssec:feed_stat} defines the feedback state of a finite-state Markov model \cite{ReAlZeNo01}, based on which the approximate SER and mean error burst length are derived in Sections~\ref{ssec:SER_analysis} and \ref{ssec:MBEL_analysis}, respectively. The spatial diversity gain is determined from the SER bounds in \secref{ssec:diversity}.

\subsection{Feedback States} \label{ssec:feed_stat}
The feedback state for the $n$th data block is defined by the pair $(\beta[n-1],\hat{\beta}[n-1])$ of true and estimated power scaling factors. For $n=2,\ldots,N$, it follows from \eqref{eq:power_scale} and \eqref{eq:power_scale_est} that this state can be characterized by the norms of the transmitted and detected data blocks as $(\beta[n-1],\hat{\beta}[n-1])=(\|\bm{x}[n-1]\|,\|\hat{\bm{x}}[n-1]\|)$. To determine the possible values of these norms, consider square $M$-QAM with unit average symbol power. The set of distinct symbol energies is given by $\mathcal{E}^M\triangleq\{3(p^2+q^2)/(2(M-1)):p,q\in\{1,3,\ldots,\sqrt{M}-1\}\}$ \cite{MaAr09}. The squared norm of each data block is the sum of the energies of its two QAM symbols. Therefore, the true and estimated power scaling factors take values in the set
\beq \label{eq:power_scale_set}
    \mathcal{B}^M\triangleq\{\sqrt{\epsilon_1+\epsilon_2}:\epsilon_1,\epsilon_2\in\mathcal{E}^M\}.
\eeq
The known reference block fixes the initial feedback state to $(\beta[0],\hat{\beta}[0])=(\sqrt{2},\sqrt{2})$. Because $\sqrt{2} \in \mathcal{B}^M$ for all $M$, an additional feedback state for the initial state is unnecessary. Consequently, the feedback state space is $\mathcal{B}^M\times\mathcal{B}^M$ and the total number of feedback states is $L=|\mathcal{B}^M|^2$. For example, $|\mathcal{B}^{16}|=5$ and $|\mathcal{B}^{64}|=21$, resulting in $L=25$ and $L=441$ for $16$- and $64$-QAM, respectively.

Theoretically, all previous symbol decisions can affect current detection through successive feedback operations. However, considering all previous symbol decisions complicates the performance analysis. Therefore, the DF process is approximated by a finite-state Markov model in which the transition probabilities depend on the preceding feedback state and the instantaneous received SNR \cite{ReAlZeNo01}. Specifically, the SER analysis in \secref{ssec:SER_analysis} and the error burst analysis in \secref{ssec:MBEL_analysis} rely on the following approximations:
\begin{itemize}
    \item[(A1)] The channel is quasi-static over four consecutive symbol intervals, as in \eqref{eq:quasi_static}.
    \item[(A2)] The effective channel matrix $\bm{R}_e[n-1]$ and the estimated scaling factor $\hat{\beta}[n-1]$ depend on the common noise $\bm{z}[n-1]$. This dependence is neglected in the evaluation of the conditional detection probabilities, as detailed in \appxref{app:ser_calculation}.
    \item[(A3)] For a given feedback state and received SNR, the detection of the current block is independent of the earlier decisions, so the feedback state forms a first-order Markov chain.
\end{itemize}
The accuracy of the resulting approximate SER and mean error burst length is verified in \secref{sec:Result} by simulations that impose none of these approximations. In contrast, the diversity analysis in \secref{ssec:diversity} relies only on (A1).

\subsection{SER Analysis} \label{ssec:SER_analysis}
Consider realizations of a transmitted data block $\bm{x}[n]=\bm{x}=[x_1\;x_2]^T$ and a feedback state $(\beta[n-1],\hat{\beta}[n-1])=(\beta,\hat{\beta})$. Under the quasi-static channel approximation in \eqref{eq:quasi_static}, the channel gain for the $n$th block is $\gamma[n]$, where $\gamma[n]\triangleq\|\bm{h}[n-1]\|^2$.
For given $\gamma[n]$, the instantaneous received SNR is given by
\beq \label{eq:rx_snr}
    \xi[n]=\zeta\gamma[n].
\eeq

For square $M$-QAM, the RX detects a given symbol when the real and imaginary components of the symbol estimate lie between the decision boundaries of the corresponding pulse amplitude modulation (PAM) levels \cite{JaMo10}. With unit average symbol power, the distance between adjacent PAM levels is $2a_M$, where $a_M=\sqrt{1.5/(M-1)}$.
For a PAM level $\ell$, the lower and upper decision boundaries are $T_{\rm low}(\ell)=\ell-a_M$ and $T_{\rm up}(\ell)=\ell+a_M$, except that $T_{\rm low}(\ell)=-\infty$ for the smallest level and $T_{\rm up}(\ell)=+\infty$ for the largest level. Let $\mu_i[n]$ denote the $i$th entry of $\bm{\mu}[n]$ in \eqref{eq:block_est_mean}. For given realizations $\mu_i[n]=\mu_i$ and $\varsigma^2[n]=\varsigma^2$, it follows from \eqref{eq:block_est_dist} that $\Re\{\tilde{x}_i[n]\}$ is a Gaussian random variable with mean $\Re\{\mu_i\}$ and variance $\varsigma^2/2$. Therefore, the conditional probability that the real component of the $i$th symbol is detected as the PAM level $\ell$ is  given by \cite{JaMo10}
\beqi \label{eq:pam_det_prob}
    \Pr\left(\Re\{\hat{x}_i[n]\} \!=\! \ell \mid \mu_i, \varsigma^2\right) &=& Q\left(\tfrac{T_{\rm low}(\ell)-\Re\{\mu_i\}}{\varsigma/\sqrt{2}}\right) \nonum\\
    && \qquad-Q\left(\tfrac{T_{\rm up}(\ell)-\Re\{\mu_i\}}{\varsigma/\sqrt{2}}\right). ~~~~~~
\eeqi
The conditional probability for the imaginary component is obtained by replacing $\Re\{\mu_i\}$ with $\Im\{\mu_i\}$ in \eqref{eq:pam_det_prob}.

From \eqref{eq:block_est_dist}, the real and imaginary components of $\tilde{x}_i[n]$ are independent for given realizations $\mu_i[n]=\mu_i$ and $\varsigma^2[n]=\varsigma^2$. Therefore, the conditional probability that the $i$th symbol is detected as $\hat{x}$ is obtained by multiplying the probabilities for the corresponding PAM levels $\Re\{\hat{x}\}$ and $\Im\{\hat{x}\}$ and averaging the product over $\mu_i[n]$ and $\varsigma^2[n]$ given $\bm{x}$, $\beta$, $\hat{\beta}$, and $\xi$ as
\beqi
    &&\Pr\left( \hat{x}_i[n]=\hat{x}\mid\bm{x},\beta,\hat{\beta},\xi \right) \nonum\\
    &&\quad=\mathbb{E}\Bigl\{\Pr\!\left(\Re\{\hat{x}_i[n]\} \!=\! \Re\{\hat{x}\}\!\mid\! \mu_i[n], \varsigma^2[n]\right) \nonum\\
    &&\qquad\times \Pr\!\left(\Im\{\hat{x}_i[n]\} \!=\! \Im\{\hat{x}\}\!\mid \!\mu_i[n], \varsigma^2[n]\right) \!\Big| \bm{x},\beta,\hat{\beta},\xi\Bigr\}.~~~~~
    \label{eq:symbol_det_prob}
\eeqi
From \eqref{eq:block_est_dist}, the two symbol estimates are independent for given realizations of $\bm{\mu}[n]$ and $\varsigma^2[n]$. Therefore, the conditional probability that the transmitted block is detected as $\hat{\bm{x}}=[\hat{x}_1\;\hat{x}_2]^T$ is written as
\beqi \label{eq:block_det_prob}
    &&\Pr\!\left(\hat{\bm{x}}[n]=\hat{\bm{x}}\mid\bm{x},\beta,\hat{\beta},\xi\right) \nonum\\
    &&\quad=\mathbb{E}\Biggl\{\prod_{i=1}^{2}\Pr\!\left(\hat{x}_i[n]=\hat{x}_i\mid\bm{\mu}[n],\varsigma^2[n]\right)\Biggm|\bm{x},\beta,\hat{\beta},\xi\Biggr\},~~~~~
\eeqi
where the expectation is taken over $\bm{\mu}[n]$ and $\varsigma^2[n]$ given $\bm{x},\beta,\hat{\beta},\xi$.

Let $\bm{T}(\xi)\in\mathbb{R}^{L\times L}$ denote the transition probability matrix for given $\xi$. The feedback states are arranged in increasing order of $\beta$ and, for each $\beta$, in increasing order of $\hat{\beta}$. The rows and columns of $\bm{T}(\xi)$ and the entries of the $L\times1$ vectors defined below follow this ordering and are indexed by the corresponding feedback states, e.g., $[\bm{T}(\xi)]_{(\beta,\hat{\beta}),(\beta',\hat{\beta}')}$ denotes the transition probability from $(\beta,\hat{\beta})$ to the next feedback state $(\beta',\hat{\beta}')$. Summing the conditional block detection probabilities over the detected blocks with $\|\hat{\bm{x}}\|=\hat{\beta}'$ and averaging over the transmitted blocks with $\|\bm{x}\|=\beta'$ yields the transition probability as
\beqi \label{eq:state_transition}
    \![\bm{T}(\xi)]_{(\beta,\hat{\beta}),(\beta',\hat{\beta}')} &\triangleq& \Pr\left((\beta[n],\hat{\beta}[n])  \!=\!(\beta',\hat{\beta}')\,\middle|\,\beta,\hat{\beta},\xi\right) \nonum\\
    &=& \frac{1}{M^2}\!\!\sum_{\|\bm{x}\|=\beta'} \! \sum_{\|\hat{\bm{x}}\|=\hat{\beta}'} \!\!\!\Pr\!\left(\hat{\bm{x}}[n]\!=\!\hat{\bm{x}}\mid\bm{x},\beta,\hat{\beta},\xi\right), \nonum\\
\eeqi
where $\|\bm{x}\|=\beta'$ denotes that the summation is taken over the transmitted blocks $\bm{x}$ such that $\|\bm{x}\|=\beta'$. The coefficient $1/M^2$ stems from the equiprobable data symbols.

For given $\xi[1]=\xi_1,\ldots,\xi[n]=\xi_n$, let $\bm{\pi}[n]\in\mathbb{R}^{L \times 1}$ denote the feedback state probability vector, whose entry $[\bm{\pi}[n]]_{(\beta,\hat{\beta})}$ is the probability that the feedback state is $(\beta,\hat{\beta})$ after detection of the $n$th data block. Multiplying $[\bm{\pi}[n-1]]_{(\beta,\hat{\beta})}$ by $[\bm{T}(\xi_n)]_{(\beta,\hat{\beta}),(\beta',\hat{\beta}')}$ yields the joint probability of the preceding feedback state $(\beta,\hat{\beta})$ and the next feedback state $(\beta',\hat{\beta}')$. Summing these joint probabilities over all preceding feedback states $(\beta,\hat{\beta})$ yields $[\bm{\pi}[n]]_{(\beta',\hat{\beta}')}$ as follows:
\beqi \label{eq:state_prob}
    [\bm{\pi}[n]]_{(\beta',\hat{\beta}')} &\triangleq& \Pr\left((\beta[n],\hat{\beta}[n])=(\beta',\hat{\beta}')\,\mid\,\xi_1,\ldots,\xi_n\right) \nonumber\\
    &=& \sum_{\beta,\hat{\beta}\in\mathcal{B}^{M}}[\bm{\pi}[n-1]]_{(\beta,\hat{\beta})}[\bm{T}(\xi_n)]_{(\beta,\hat{\beta}),(\beta',\hat{\beta}')}.~~~~
\eeqi
Based on \eqref{eq:state_prob}, the recursive relation of $\bm{\pi}[n]$ is obtained as
\beq \label{eq:state_recursion}
    \bm{\pi}^T[n]=\bm{\pi}^T[n-1]\bm{T}(\xi_n)=\bm{\pi}^T[0]\prod_{m=1}^{n}\bm{T}(\xi_m),
\eeq
where the initial vector $\bm{\pi}[0]$ has a unit entry at the position corresponding to the feedback state $(\sqrt{2},\sqrt{2})$ and zero entries elsewhere. Here, the matrices $\{\bm{T}(\xi_m)\}$ in the product are multiplied from left to right in increasing order of $m$.

For a given $\xi$, let $\bm{p}(\xi)\in\mathbb{R}^{L\times1}$ denote the vector of conditional symbol error probabilities, whose entry $[\bm{p}(\xi)]_{(\beta,\hat{\beta})}$ is the probability that a symbol is incorrectly detected for given $(\beta,\hat{\beta})$ and $\xi$. This probability is obtained by averaging the complement of the conditional probability of correctly detecting the $i$th symbol in \eqref{eq:symbol_det_prob} as
\beq \label{eq:state_ser}
    [\bm{p}(\xi)]_{(\beta,\hat{\beta})} \!=\! 1\!-\!\frac{1}{2M^2}\sum_{\bm{x}}\sum_{i=1}^{2}\Pr\left( \hat{x}_i[n] \!=\! x_i \,\middle|\, \bm{x},\beta,\hat{\beta},\xi \right).
\eeq

The approximate SER is obtained by averaging the conditional symbol error probability of each data block over the instantaneous received SNRs and the data blocks. For $\bm{\pi}[n-1]$ and $\bm{p}(\xi_n)$, their inner product $\bm{\pi}^T[n-1]\bm{p}(\xi_n)$ provides the conditional symbol error probability of the $n$th data block for given received SNR realizations $\xi_1,\ldots,\xi_n$. Therefore, the approximate SER is given by
\beqi \label{eq:ser_imp}
    P(\zeta)&=&\frac{1}{N}\sum_{n=1}^{N}\mathbb{E}\left\{\bm{\pi}^T[n-1]\bm{p}(\xi[n])\right\} \nonum\\
    &\overset{\eqref{eq:state_recursion}}{=}&\frac{1}{N}\sum_{n=1}^{N}\int_0^\infty\cdots\int_0^\infty\bm{\pi}^T[0]\left[\prod_{m=1}^{n-1}\bm{T}(\xi_m)\right]\bm{p}(\xi_n) \nonum\\
    &&\quad\times f_{\xi[1],\ldots,\xi[n]}(\xi_1,\ldots,\xi_n;\zeta)\,d\xi_1\cdots d\xi_n,
\eeqi
where the matrix product is defined as $\bm{I}_L$ for $n=1$ and $f_{\xi[1],\ldots,\xi[n]}(\xi_1,\ldots,\xi_n;\zeta)$ denotes the joint probability density function (PDF) of the received SNRs for a given $\zeta$.

Since $\gamma[n]$ is a Gamma-distributed random variable with shape parameter $K$ and unit scale parameter \cite{SiAl04}, $\xi[n]$ follows a Gamma distribution with shape parameter $K$ and scale parameter $\zeta$. From the first-order Gauss--Markov process in \eqref{eq:channel_model}, the channel coefficient correlation between consecutive DSTLC blocks is $\eta^2$ since each block contains two symbol intervals, and the correlation coefficient between $\xi[m]$ and $\xi[n]$ is $\eta^{4|m-n|}$. Consequently, $f_{\xi[1],\ldots,\xi[n]}(\xi_1,\ldots,\xi_n;\zeta)$ is the joint PDF of an exponentially correlated multivariate Gamma distribution for $n \ge 2$ and $0<\eta<1$, expressed as \cite{KaZoKo03}
\beqi \label{eq:rx_snr_joint_pdf}
    f_{\xi[1],\ldots,\xi[n]}\!\!&&\!\!(\xi_1,\ldots,\xi_n;\zeta) \nonum\\
    &=&\frac{(\xi_1\xi_n)^{(K-1)/2}}{\Gamma(K)\zeta^K \delta_\zeta^{n-1}\eta^{2(K-1)(n-1)}} \nonum\\
    &&\times\exp\left(-\frac{\xi_1+\xi_n+(1+\eta^4)\sum_{m=2}^{n-1}\xi_m}{\delta_\zeta}\right) \nonum\\
    &&\times\prod_{m=1}^{n-1}I_{K-1}\left(\frac{2\eta^2\sqrt{\xi_m\xi_{m+1}}}{\delta_\zeta}\right).
\eeqi
Here, $\delta_\zeta\triangleq\zeta(1-\eta^4)$, and $\Gamma(\cdot)$ and $I_{K-1}(\cdot)$ denote the Gamma function and modified Bessel function of the first kind of order $K-1$, respectively. For $n=1$, the marginal PDF $f_{\xi[1]}(\xi_1;\zeta)$ for a Gamma random variable with shape parameter $K$ and scale parameter $\zeta$ is used instead of the joint PDF in \eqref{eq:rx_snr_joint_pdf}.

For $\eta=1$, i.e., for a static channel, $\xi[1]=\cdots=\xi[N]=\xi$. In this case, \eqref{eq:state_recursion} reduces to $\bm{\pi}^T[n]=\bm{\pi}^T[0]\bm{T}^{n}(\xi)$, and the multiple integral in \eqref{eq:ser_imp} reduces to the single integral $P(\zeta)=\frac{1}{N}\sum_{n=1}^{N}\int_0^\infty\bm{\pi}^T[0]\bm{T}^{n-1}(\xi)\bm{p}(\xi)f_{\xi[1]}(\xi;\zeta)\,d\xi$. The block error probabilities for the mean error burst length in \secref{ssec:MBEL_analysis} also reduce to single integrals in the same manner.

For comparison, the approximate SER with perfect DF is further derived. Perfect DF is the ideal case in which the true scaling factor is used for the current data block detection regardless of symbol errors in the previous detection. This ideal case provides a performance benchmark to evaluate the degradation caused by the DF error propagation. Since the RX uses the true power scaling factor, the conditional symbol error probability with perfect DF is $[\bm{p}(\xi)]_{(\beta,\beta)}$. Therefore, following the derivation of \eqref{eq:ser_imp} and replacing the conditional symbol error probability with $[\bm{p}(\xi)]_{(\beta,\beta)}$, the approximate SER with perfect DF is written as

\beq \label{eq:ser_perf}
    P_{\rm perf}(\zeta) = \frac{\zeta^{-K}}{N(K-1)!}\int_0^\infty \psi(\xi)\xi^{K-1}e^{-\xi/\zeta}\,d\xi,
\eeq
where $\psi(\xi)$ denotes the sum of the conditional symbol error probabilities over the $N$ data blocks with perfect DF, defined as
\beq \label{eq:ser_sum_perf}
    \!\psi(\xi)\!\triangleq\![\bm{p}(\xi)]_{(\sqrt{2},\sqrt{2})}+(N\!-\!1)\!\!\sum_{\beta\in\mathcal{B}^M}p_\mathcal{B}^M[\beta]\,[\bm{p}(\xi)]_{(\beta,\beta)}
\eeq
for the probability mass function of $\beta[n]$ given by
\beq \label{eq:power_scale_pmf}
    p_\mathcal{B}^M[\beta] \triangleq \Pr\left(\beta[n] = \beta \right) = \frac{1}{M^2} \sum_{\bm{x}:\|\bm{x}\|=\beta}1.
\eeq
Since perfect DF prevents error propagation, $P_{\rm perf}(\zeta)$ depends only on the marginal PDF of the received SNR and is thus independent of $\eta$.

While \eqref{eq:ser_imp} provides the expression for SER evaluation, its calculation relies on a numerical method due to the difficulty of analytically evaluating the multiple integral over the correlated received SNRs. Numerical quadrature can be
used to compute such multiple integrals \cite{YaWoToZhCh23}. The details of calculating the derived SERs are provided in \appxref{app:ser_calculation}.

\tabref{tab:required_snr_df} compares the system SNRs required with imperfect and perfect DF at three target SERs for $M=16$, $K=2$, $N=200$, and $f_dT_s=10^{-3}$. For the target SERs $10^{-3}$--$10^{-5}$, the required SNR gap is constant at $1.1 \; {\rm dB}$. This constant gap indicates that the SER curves with imperfect and perfect DF have identical slopes in this SER range, i.e., error propagation causes only a constant SNR loss.

\begin{table}[t]
    \caption{Required System SNRs for Target SERs With Imperfect and Perfect DF When $M=16$, $K=2$, $N=200$, and $f_dT_s=10^{-3}$.}
    \label{tab:required_snr_df}
    \centering
    \renewcommand{\arraystretch}{0.85}
    \begin{tabular}{cccc}
        \toprule
        \textbf{Target} & \multicolumn{2}{c}{\textbf{Required system SNR (dB)}} & \textbf{SNR gap} \\
        \cmidrule{2-3}
        \textbf{SER} & \textbf{Imperfect DF} & \textbf{Perfect DF} & \textbf{(dB)} \\
        \midrule
        $10^{-3}$ & 28.7 & 27.6 & 1.1 \\
        $10^{-4}$ & 33.9 & 32.7 & 1.1 \\
        $10^{-5}$ & 38.9 & 37.8 & 1.1 \\
        \bottomrule
    \end{tabular}
\end{table}

\subsection{Spatial Diversity Analysis} \label{ssec:diversity}

Typically, the achievable spatial diversity gain can be limited by error propagation during the DF process \cite{PrVa04}. However, the constant SNR gap in \tabref{tab:required_snr_df} suggests that the imperfect and perfect DF achieve the same spatial diversity gain. Since this observation is limited to a finite SNR range, lower and upper bounds on the SER in \eqref{eq:ser_imp} are derived, and their high-SNR behavior is examined to rigorously determine the spatial diversity gain of the proposed DF-based scheme.

The lower bound is obtained by counting only symbol errors in the first data block. For the upper bound, all symbols in a frame containing at least one symbol error are counted as incorrectly detected. The resulting SER bounds are derived in \appxref{app:ser_bounds} as
\beq \label{eq:ser_snr_bounds}
    C_{\rm low}\zeta^{-K}\le P(\zeta)\le C_{\rm up}\zeta^{-K},\qquad \zeta\ge1,
\eeq
where $C_{\rm low}$ and $C_{\rm up}$ are positive, finite constants independent of $\zeta$, defined in \eqref{eq:ser_lb_const} and \eqref{eq:ser_ub_imp}, respectively. Neither bound relies on approximation (A2) or (A3). Both bounds are derived from the error events of the DF RX under (A1), where the DF RX and the RX with perfect DF are compared for the same realizations of the data symbols, channels, and noise. Therefore, \eqref{eq:ser_snr_bounds} holds not only for the approximate SER in \eqref{eq:ser_imp} but also for the actual SER of the DF RX under the quasi-static channel in \eqref{eq:quasi_static}.

For $\zeta>1$, taking logarithms in \eqref{eq:ser_snr_bounds} and dividing by $\log\zeta$ show that $\log P(\zeta)/\log\zeta$ lies between $\log C_{\rm low}/\log\zeta-K$ and $\log C_{\rm up}/\log\zeta-K$, both of which converge to $-K$ as $\zeta\to\infty$. Therefore, from the definition of diversity gain \cite[eq. (1.19), p. 15]{Ja01}, the proposed DF-based DSTLC achieves the full spatial diversity gain, i.e., the receive diversity order of $K$, under quasi-static channels as
\beq \label{eq:diversity_gain}
    -\lim_{\zeta\to\infty}\frac{\log P(\zeta)}{\log\zeta}=K.
\eeq

\subsection{Error Burst Analysis} \label{ssec:MBEL_analysis}
To further investigate the robustness against error propagation, the mean error burst lengths with imperfect and perfect DF are compared.

An error burst is a sequence of consecutive errors within a frame, including a single error as an error burst of length one. Error burst length can be defined at various levels, from bit and symbol to packet \cite{WiKuHoWo02}. Since DSTLC performs detection blockwise, this study considers block-level error burst length. Therefore, the mean error burst length is defined as the average number of erroneous data blocks in an error burst. A data block is declared erroneous if at least one of its two symbols is incorrectly detected. Let $A_N(\zeta)$, $B_N(\zeta)$, and $C_N(\zeta)$ denote the number of erroneous data blocks, the number of pairs of consecutive erroneous data blocks, and the number of error bursts, respectively, for given $N$ and $\zeta$. The number of error bursts is written as \cite{ReAlZeNo01}
\beq \label{eq:burst_count}
    C_N(\zeta)=A_N(\zeta) - B_N(\zeta).
\eeq
Let $a_n(\zeta)$ denote the error probability of the $n$th data block and $b_n(\zeta)$ denote the probability that both the $n$th and $(n+1)$th data blocks are erroneous for a given $\zeta$. From the definitions, the averages of $A_N(\zeta)$ and $B_N(\zeta)$ are $\mathbb{E}\{A_N(\zeta)\}=\sum_{n=1}^N a_n(\zeta)$ and $\mathbb{E}\{B_N(\zeta)\}=\sum_{n=1}^{N-1}b_n(\zeta)$, respectively. Since the sum of the error burst lengths in a frame equals $A_N(\zeta)$, dividing $\mathbb{E}\{A_N(\zeta)\}$ by $\mathbb{E}\{C_N(\zeta)\}$ gives the mean error burst length, i.e.,
\beqi \label{eq:burst_len_imp}
    \mu_N(\zeta)&\triangleq&\frac{\mathbb{E}\{A_N(\zeta)\}}{\mathbb{E}\{C_N(\zeta)\}} \overset{\eqref{eq:burst_count}}{=} \frac{\mathbb{E}\{A_N(\zeta)\}}{\mathbb{E}\{A_N(\zeta)\}-\mathbb{E}\{B_N(\zeta)\}}\nonum\\
    &=&\frac{\sum_{n=1}^{N}a_n(\zeta)}{\sum_{n=1}^{N}a_n(\zeta)-\sum_{n=1}^{N-1}b_n(\zeta)}.
\eeqi

Let $\bm{p}_{\rm B}(\xi)\in\mathbb{R}^{L\times1}$ contain the conditional block error probabilities for the same feedback states as $\bm{p}(\xi)$ and let $\bm{T}_{\rm B}(\xi)\in\mathbb{R}^{L\times L}$ contain the joint probabilities of a current block error and the next feedback state, with the same ordering as $\bm{T}(\xi)$. For given received SNRs, $\bm{T}_{\rm B}(\xi_n)\bm{p}_{\rm B}(\xi_{n+1})$ corresponds to the probability of errors in both the $n$th and $(n+1)$th data blocks. Therefore, averaging over the feedback states and correlated received SNRs yields
\beqi \label{eq:ab_prob}
    a_n(\zeta)&=&\mathbb{E}\left\{\bm{\pi}^T[n-1]\bm{p}_{\rm B}(\xi[n])\right\},\inum\\
    b_n(\zeta)&=&\mathbb{E}\left\{\bm{\pi}^T[n-1]\bm{T}_{\rm B}(\xi[n])\bm{p}_{\rm B}(\xi[n+1])\right\},\inum
\eeqi
where $n=1,\ldots,N$ for $a_n(\zeta)$ and $n=1,\ldots,N-1$ for $b_n(\zeta)$. Since the expectation in \eqref{eq:ab_prob} is taken over correlated received SNRs, $a_n(\zeta)$ and $b_n(\zeta)$ are given by the multiple integrals for $0<\eta<1$, as in \eqref{eq:ser_imp}. The detailed derivation of $a_n(\zeta)$ and $b_n(\zeta)$ used to calculate $\mu_{N}(\zeta)$ with imperfect DF and the extension of the analysis to perfect DF are provided in \appxref{app:mean_burst_length}.

\tabref{tab:mean_burst_error_length} compares the analyzed mean error burst lengths with imperfect and perfect DF. As the system SNR increases, the length gap decreases to less than one block, and detection errors with imperfect DF persist for only a few consecutive data blocks, which indicates that the proposed DF-based DSTLC scheme is robust against error propagation.

\begin{table}[t!]
    \caption{Mean Error Burst Length (Blocks) When $M=16$, $K=2$, $N=200$, and $f_dT_s=10^{-3}$.}
    \label{tab:mean_burst_error_length}
    \centering
    \renewcommand{\arraystretch}{0.85}
    \begin{tabular}{lccccc}
        \toprule
        \textbf{System SNR (dB)} & $16$ & $20$ & $24$ & $28$ & $32$ \\
        \midrule
        Imperfect DF & 3.0 & 2.5 & 2.2 & 2.1 & 2.1 \\
        Perfect DF   & 1.6 & 1.4 & 1.3 & 1.3 & 1.3 \\
        Length gap   & 1.4 & 1.1 & 0.9 & 0.8 & 0.8 \\
        \bottomrule
    \end{tabular}
\end{table}

The robustness of the proposed scheme against error propagation can be explained by the noiseless behavior of DF, which dominates at high SNR. The RX feeds back only the norm of the detected data block. Specifically, consider $16$-QAM transmission with $\bm{x}[n-1]=a_{16}[1+j\;1+j]^T$ and $\bm{x}[n]=a_{16}[1+j\;1+j]^T$, and suppose that the first symbol is detected as an adjacent constellation point while the second symbol is correctly detected. If $\hat{\bm{x}}[n-1]=a_{16}[-1+j\;1+j]^T$, the block norm is unchanged, so $\hat{\beta}[n-1]=\beta[n-1]=2a_{16}$ whereas $\hat{\bm{x}}[n-1] \neq \bm{x}[n-1]$. If $\hat{\bm{x}}[n-1]=a_{16}[3+j\;1+j]^T$, the power scaling factor ratio is $\hat{\beta}[n-1]/\beta[n-1]=\sqrt{3} \neq 1$. The block estimate in \eqref{eq:block_est} reduces to $\sqrt{3}\bm{x}[n]$ when the noise is neglected. Even with this power scaling factor mismatch, the current data block can be correctly detected for sufficiently high SNR because $\sqrt{3}a_{16}$ lies between the correct decision boundaries $0$ and $2a_{16}$ for each real and imaginary component.

However, a power scaling factor mismatch does not always preserve correct decisions. Let $r\triangleq\hat{\beta}[n-1]/\beta[n-1]$ denote the mismatch ratio. When the noise is neglected, each PAM level $\ell$ of $\bm{x}[n]$ is scaled to $r\ell$ in \eqref{eq:block_est}, and all PAM levels of square $M$-QAM with $M\ge16$ are correctly detected if and only if $(\sqrt{M}-2)/(\sqrt{M}-1)<r<(\sqrt{M}-2)/(\sqrt{M}-3)$, i.e., $2/3<r<2$ for $16$-QAM and $6/7<r<6/5$ for $64$-QAM. For example, if $\bm{x}[n-1]=a_{16}[1+j\;3+j]^T$ is detected as $\hat{\bm{x}}[n-1]=a_{16}[1+j\;1+j]^T$, then $r=1/\sqrt{3}<2/3$. In this case, the outer PAM levels $\pm3a_{16}$ of $\bm{x}[n]$ are scaled to $\pm\sqrt{3}a_{16}$ and incorrectly detected regardless of the SNR.

Nevertheless, error propagation is self-terminating. Since $\bm{x}[n]$ is independent of the previous data blocks, the next mismatch ratio $\hat{\beta}[n]/\beta[n]=\|\hat{\bm{x}}[n]\|/\|\bm{x}[n]\|$ is random, and the mismatch is removed whenever $\|\hat{\bm{x}}[n]\|=\|\bm{x}[n]\|$, e.g., when all PAM levels of $\bm{x}[n]$ are correctly detected under the mismatch ratio $r$. Consequently, at high SNR, error propagation after a detection error is governed by this noiseless mapping, and the mean error burst length converges to a constant independent of $\zeta$, as shown in \tabref{tab:mean_burst_error_length}. The range of $r$ for correct detection narrows as $M$ increases, which indicates that error propagation is more pronounced for higher-order QAM.

\section{Simulation Results}\label{sec:Result}
In this section, the performance analysis is verified, and the proposed DF-based DSTLC is compared with conventional DSTLC and DSTBC benchmarks over time-varying channels.

\subsection{Simulation Setup}
The modulation orders $M \in \{16, 64\}$ are considered in the simulations. The channel coefficients are generated by the Gauss--Markov model in \eqref{eq:channel_model} and updated at every symbol interval, i.e., the quasi-static assumption in \eqref{eq:quasi_static} is not imposed. The number of receive antennas is varied as $K\in\{2,3,4\}$ for the comparison between imperfect and perfect DF, whereas $K=2$ is used for the benchmark comparisons. The system SNR $\zeta$ and the normalized Doppler frequency $f_dT_s$ range over $4$--$40\;{\rm dB}$ and $10^{-5}$--$10^{-2}$, respectively. Each simulated point is averaged over $10^7$ frames, i.e., $4\times10^9$ data symbols for $N=200$, so that about $400$ symbol errors are counted even at an SER of $10^{-7}$.

For comparison, the following schemes are considered.
\begin{itemize}
    \item \textbf{DSTLC with PSK} (DSTLC-PSK) \cite{JoYu25a}: A DSTLC scheme using an $M$-PSK constellation.
\item \textbf{DSTLC with APSK} (DSTLC-APSK) \cite{Jo24}: A DSTLC scheme using an $M$-APSK constellation with $P_1$, $P_2$, and $P_3$ points on the inner, middle, and outer rings, respectively. The three rings have radii in the ratio $1:3:5$, normalized for unit average symbol energy. All $M$ constellation points have different phase values spaced $2\pi/M$ apart. The simulations use $(P_1,P_2,P_3)=(4,4,8)$ and $(16,16,32)$ for $M=16$ and $M=64$, respectively.
        \item \textbf{DSTLC with QAM} (DSTLC-QAM): The proposed DF-based DSTLC scheme using an $M$-QAM constellation.
    \item \textbf{DSTBC with QAM} (DSTBC-QAM) \cite{HwNaChTa03}: A DF-based DSTBC scheme using an $M$-QAM constellation. For an identical spatial diversity gain of two, a $2 \times 1$ DSTBC is considered, although DSTBC can be extended to more transmit antennas, e.g., based on quasi-orthogonal designs \cite{ZhJa05}. Each transmit antenna has a power of $1/2$, yielding a total average transmit power of $1$ as in the DSTLC schemes. Improved detection schemes have also been developed for DSTBC, e.g., multiple-symbol differential detection \cite{XuWaNgHa11}, which jointly processes more than two received blocks and can also be applied to DSTLC. For a fair comparison, all schemes employ differential detection based on two consecutive received blocks.
\end{itemize}
Notably, the computational complexity for detection of DSTLC-APSK is $\mathcal{O}(M^2)$ due to joint ML detection over $M^2$ symbol pairs \cite{Jo24}, whereas the symbolwise PSK detection of DSTLC-PSK has a complexity of at most $\mathcal{O}(M)$. Both DSTLC-QAM and DSTBC-QAM perform symbolwise QAM detection after linear combining, which reduces to two PAM slicers with a complexity of $\mathcal{O}(\sqrt{M})$.

\subsection{Performance Evaluation}

\begin{figure}[!t]
    \centering
    \includegraphics[width=0.95\columnwidth]{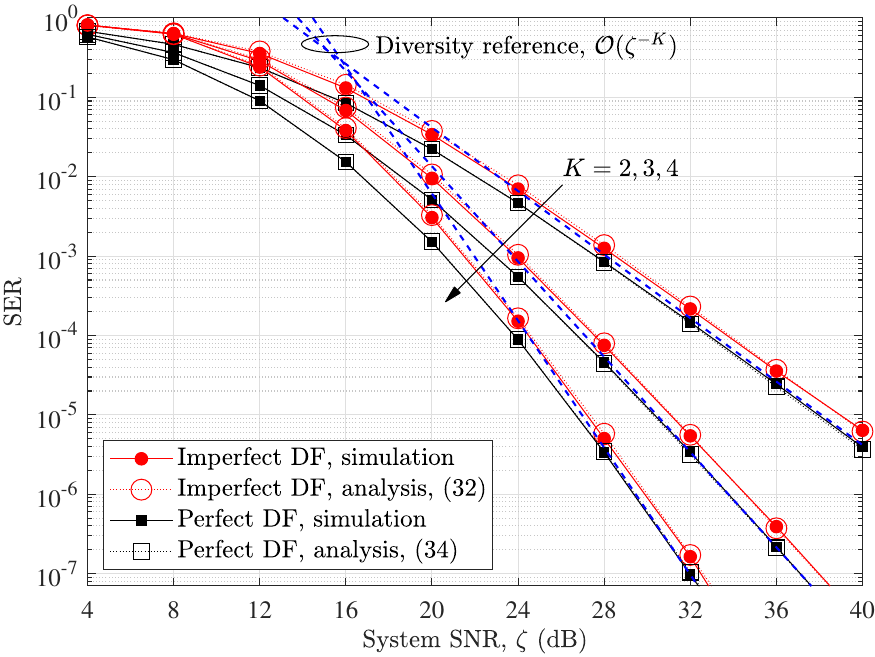}
    \caption{SER performance comparison of the proposed DF-based DSTLC and DSTLC with perfect DF over system SNR for $K\in\{2,3,4\}$ when $M=16$, $N=200$, and $f_dT_s=10^{-3}$.}
    \label{fig:DF_comp}
\end{figure}

\figref{fig:DF_comp} presents the simulated and analyzed SERs of the proposed DF-based DSTLC scheme with imperfect and perfect DF for $K\in\{2,3,4\}$ when $M=16$, $N=200$, and $f_dT_s=10^{-3}$. The SERs in \eqref{eq:ser_imp} and \eqref{eq:ser_perf} closely match the corresponding simulation curves. The analyzed SER with imperfect DF is slightly higher than the simulated SER, which indicates that approximations (A2) and (A3) yield a slightly conservative SER estimate. For each $K$, the required SNR gap between imperfect and perfect DF is approximately $1\;{\rm dB}$ in the high-SNR regime. The SER with imperfect DF decreases as $\zeta^{-K}$ in this regime. These results verify the accuracy of the SER analysis and confirm that the proposed scheme achieves the full spatial diversity gain of $K$ in \eqref{eq:diversity_gain} with only a small performance loss due to error propagation during DF. The analysis is presented for $M=16$ with $L=25$ feedback states. The same procedure applies to $M=64$, but the computational cost of $\bm{T}(\xi)$ increases with $L=441$ feedback states and $M^2=4096$ transmitted blocks.

\begin{figure}[!t]
    \centering
        \includegraphics[width=0.95\columnwidth]{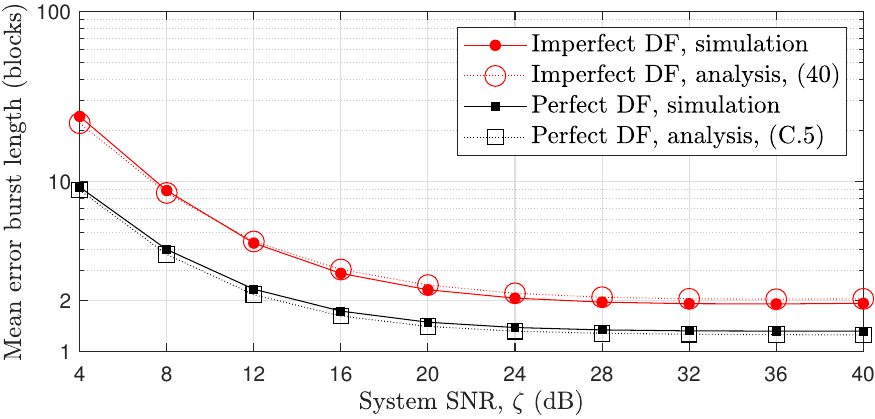}
    \caption{Mean error burst length comparison of the proposed DF-based DSTLC and DSTLC with perfect DF over system SNR when $M=16$, $K=2$, $N=200$, and $f_dT_s=10^{-3}$.}
    \label{fig:MBEL_comp}
\end{figure}

\figref{fig:MBEL_comp} shows the simulated and analyzed mean error burst lengths with imperfect and perfect DF when $M=16$, $K=2$, $N=200$, and $f_dT_s=10^{-3}$. The mean error burst lengths obtained from \eqref{eq:burst_len_imp} and \eqref{eq:burst_len_perf} closely match the corresponding simulation curves. As $\zeta$ increases, both mean error burst lengths initially decrease rapidly and then saturate. From $24$ to $40\;{\rm dB}$, bursts with imperfect DF last approximately two data blocks, and the length gap between imperfect and perfect DF remains nearly constant at less than one block. This small gap demonstrates that error propagation due to DF has little effect on the error performance.

\begin{figure}[t!]
    \centering
    \includegraphics[width=0.95\columnwidth]{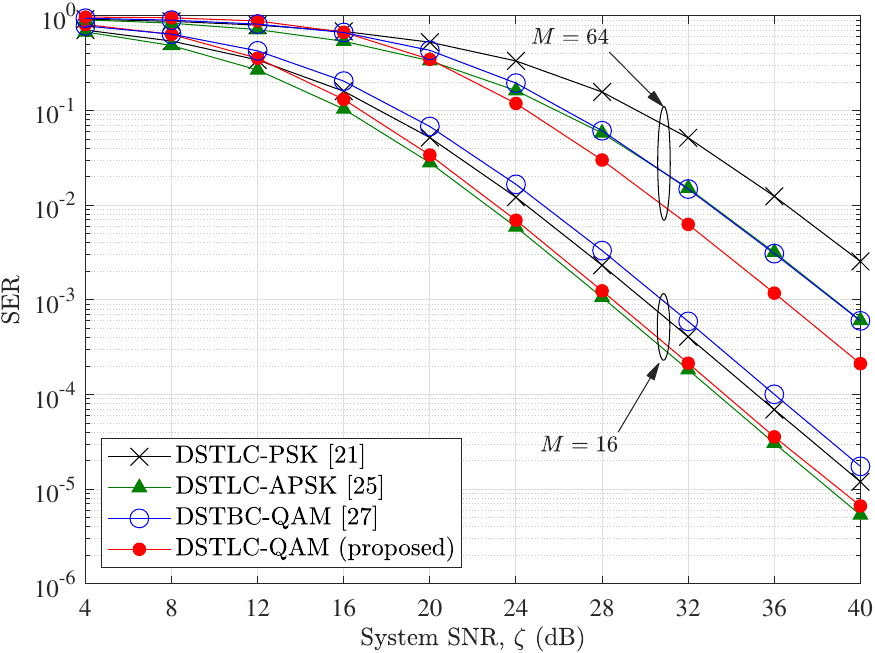}
    \caption{SER performance comparison over system SNR $\zeta$ when $K=2$, $N = 200$, and $f_d T_s = 10^{-3}$.}
    \label{fig:SNR_vs_SER}
\end{figure}

\figref{fig:SNR_vs_SER} compares the SERs of DSTLC-QAM and the three benchmarks over system SNR $\zeta$ for $M\in\{16,64\}$ when $K=2$, $N=200$, and $f_dT_s=10^{-3}$. For $M=16$, DSTLC-QAM achieves a lower SER than DSTLC-PSK and DSTBC-QAM, but a slightly higher SER than DSTLC-APSK. However, DSTLC-QAM achieves the lowest SER for $M=64$. DSTLC-APSK uses distinct phases for constellation points to avoid amplitude ambiguity \cite{Jo24}. Under this restriction, the minimum distance between APSK constellation points decreases rapidly as $M$ increases. Consequently, DSTLC-QAM outperforms DSTLC-APSK for higher-order modulation. The SER advantage of DSTLC-QAM over DSTBC-QAM is consistent with the quasi-static high-SNR coding-gain analysis in \cite{LeJoJa26}, where DSTLC requires approximately $3\;{\rm dB}$ less SNR than the reciprocal DSTBC for $M$-PSK. This gain arises because the $2\times1$ DSTBC splits the transmit power between two transmit antennas, whereas the $1\times 2$ DSTLC uses the full transmit power at a single transmit antenna and collects it with two receive antennas.

\begin{figure}[t!]
    \centering
    \includegraphics[width=0.95\columnwidth]{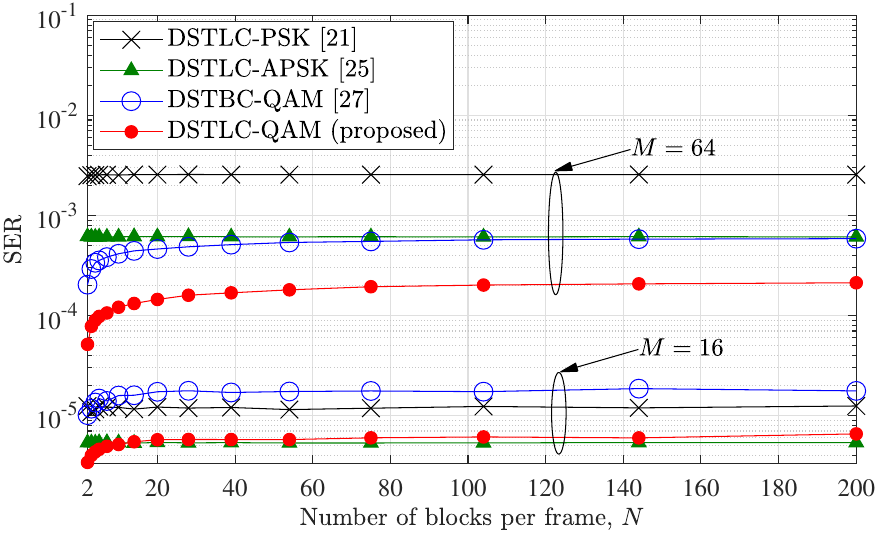}
    \caption{SER performance comparison over the number of blocks per frame $N$ when $K=2$, $\zeta = 40\;{\rm dB}$, and $f_d T_s = 10^{-3}$.}
    \label{fig:N_vs_SER}
\end{figure}

\begin{figure}[t!]
    \centering
    \includegraphics[width=0.95\columnwidth]{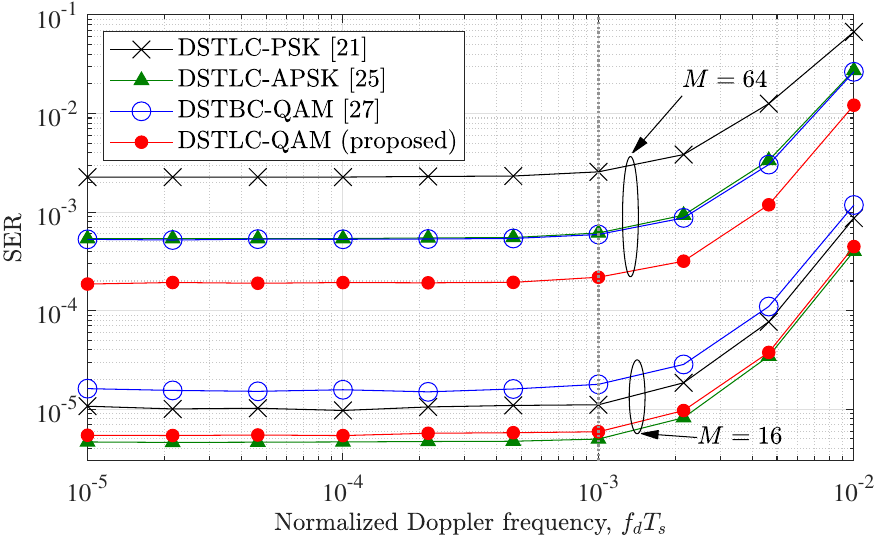}
    \caption{SER performance comparison over normalized Doppler frequency $f_dT_s$ when $K=2$, $\zeta = 40\;{\rm dB}$, and $N = 200$. The vertical dashed line indicates $f_dT_s=10^{-3}$, which is used in Figs. \ref{fig:DF_comp}--\ref{fig:N_vs_SER}.}
    \label{fig:fdTs_vs_SER}
\end{figure}

\figref{fig:N_vs_SER} shows the SER performance over the number of blocks per frame $N$ when $\zeta=40\;{\rm dB}$, $K=2$, and $f_dT_s=10^{-3}$. As $N$ increases, the SERs of DSTLC-QAM and DSTBC-QAM, which use DF, initially increase and then saturate, whereas those of DSTLC-PSK and DSTLC-APSK are constant. The initial increase occurs because the first data block is detected with the known scaling factor $\beta[0]$, i.e., without error propagation, and the contribution of this block to the frame-averaged SER decreases as $N$ increases. The SER then saturates because error propagation is self-terminating, as discussed in \secref{ssec:MBEL_analysis}, so that the per-block SER converges to a constant. Meanwhile, a small $N$ increases the overhead of the reference block because the transmission efficiency is $2N/(2N+2)$. For $M=16$, DSTLC-QAM outperforms DSTLC-PSK and DSTBC-QAM and exhibits only a negligible performance loss compared with DSTLC-APSK for large $N$. For $M=64$, DSTLC-QAM outperforms all three benchmarks over the entire range of $N$, maintaining its SER advantage even for long frames.

To investigate the impact of DF on robustness against channel variations, \figref{fig:fdTs_vs_SER} compares the SERs over normalized Doppler frequency $f_dT_s$ when $\zeta = 40\;{\rm dB}$ and $N = 200$. Like the SER curves of the benchmark schemes, the SER curve of the proposed scheme remains flat for $f_dT_s \le 10^{-3}$, while it begins to increase for $f_dT_s > 10^{-3}$. From $f_dT_s=10^{-3}$ to $10^{-2}$, the SER of DSTLC-QAM increases by factors of approximately $76$ and $56$ for $M=16$ and $64$, respectively, which are comparable to those of the benchmark schemes, i.e., $26$--$80$. This result shows that DF does not introduce additional vulnerability to channel variations.

\begin{remark}\label{rem:floor}
The SER increase for large $f_dT_s$ stems from the channel variations neglected in \eqref{eq:quasi_static}. For $\eta<1$, the received signal matrix in \eqref{eq:rx_matrix_recur} contains an additional term proportional to the channel difference between consecutive blocks, which scales with the transmit power. Unlike the noise terms, this mismatch term does not decrease as $\zeta$ increases, which results in an irreducible error floor for all differential schemes, including DSTLC-PSK and DSTBC-QAM. Therefore, the full spatial diversity gain in \eqref{eq:diversity_gain} characterizes the regime where the channel variation over two consecutive blocks is negligible compared with the noise, e.g., $f_dT_s\le10^{-3}$ for $\zeta\le40\;{\rm dB}$ in \figref{fig:fdTs_vs_SER}. The error floor in time-varying channels is analyzed in \cite{LeJoJa26}.
\end{remark}

\section{Conclusion} \label{sec:Conclusion}
This paper proposed a DF-based DSTLC scheme for non-constant modulus constellations. The RX estimates the power scaling factor from the norm of the previously detected data block to resolve the amplitude ambiguity caused by the power scaling factor. For square $M$-QAM, the approximate SER and mean error burst length were derived using a finite-state Markov model of the DF process that considers error propagation. Lower and upper bounds on the SER showed that the proposed scheme achieves full spatial diversity under quasi-static channels. The analyses demonstrated the robustness against error propagation, and numerical simulations over time-varying channels modeled by the first-order Gauss--Markov process verified their accuracy. For $M=64$, the proposed scheme outperformed DSTLC-PSK, DSTLC-APSK, and DSTBC-QAM. Extending the analysis to time-varying channels and non-square QAM, applying DF to other non-constant modulus constellations such as APSK without the distinct-phase constraint, and combining the proposed scheme with multiple-symbol differential detection are left for future work.

\appendices
\renewcommand{\theequation}{\thesection.\arabic{equation}}

\section{Calculation of SERs in \eqref{eq:ser_imp} and \eqref{eq:ser_perf}} \label{app:ser_calculation}
\setcounter{equation}{0}
The SERs in \eqref{eq:ser_imp} and \eqref{eq:ser_perf} are calculated by numerical quadrature in two steps: the averages in \eqref{eq:symbol_det_prob} and \eqref{eq:block_det_prob} are first evaluated for each $\xi$ to obtain $\bm{p}(\xi)$ and $\bm{T}(\xi)$, and these are then averaged over the received SNRs.

To compute the conditional probabilities for given $\bm{x}$, $(\beta,\hat{\beta})$, and $\xi$, consider the conditional mean and variance derived in \secref{ssec:eff_noise_approx}. Since $\bm{R}_e^H[n-1]\bm{R}_e[n-1]=G[n-1]\bm{I}_2$, the conditional mean in \eqref{eq:block_est_mean} can be written as $\bm{\mu}[n]=\hat{\beta}\sigma\|\bm{h}\|\|\bm{x}\|\bm{v}/G[n-1]$, where $\bm{v}\triangleq\bm{R}_e^H[n-1](\bm{R}_e[n-1]-\bm{Z}_e[n-1])\bm{x}/(\sigma\beta\|\bm{h}\|\|\bm{x}\|)$.
Under the quasi-static channel approximation in \eqref{eq:quasi_static}, the received vector in \eqref{eq:rx_signal} is $\bm{r}_i[n-1]\simeq\bm{h}s_i[n-1]+\bm{z}_i[n-1]$ for $i=1,2$. Therefore, the component of each received vector orthogonal to $\bm{h}$ contains only noise. Taking the inner product of $\bm{r}_i[n-1]$ with the unit vector $\bm{h}/\|\bm{h}\|$ gives a scalar with signal term $\|\bm{h}\|s_i[n-1]$. From \eqref{eq:eff_chan_mat} and the definition of $\bm{v}$, the total normalized energy of the two inner products is $\|\bm{v}\|^2=\sum_{i=1}^{2}|\bm{h}^H\bm{r}_i[n-1]|^2/(\sigma^2\|\bm{h}\|^2)$. The remaining normalized energy $W=G[n-1]/\sigma^2-\|\bm{v}\|^2$ is the noise energy in the $K-1$ directions orthogonal to $\bm{h}$. For $K\geq2$, these $2(K-1)$ normalized noise components are independent $\mathcal{CN}(0,1)$ random variables and are independent of the noise in the two inner products \cite{PrVa04}. Therefore, $W$ is independent of $\bm{v}$ and follows $\mathrm{Gamma}(2K-2,1)$. With imperfect DF, $\bm{v}$, $W$, and $\hat{\beta}[n-1]$ depend on the common component $\bm{z}[n-1]$ for $n \ge 2$. For analytical tractability, the dependence between $(\bm{v},W)$ and $\hat{\beta}[n-1]$ is neglected for the evaluation of the averages in \eqref{eq:symbol_det_prob} and \eqref{eq:block_det_prob}, which corresponds to approximation (A2) in \secref{ssec:feed_stat}.

Since $\bm{v}\sim\mathcal{CN}(\beta\sqrt{\xi}\bm{x}/\|\bm{x}\|,\bm{I}_2)$, the integral over $\bm{v}$ is evaluated by Gauss--Hermite quadrature, and the integral over the Gamma random variable $W$ is evaluated by generalized Gauss--Laguerre quadrature with weight $w^{2K-3}e^{-w}$ \cite{YaWoToZhCh23}. Let $(\bm{v}_u,W_u)$ and $\rho_u$, $u=1,\ldots,U$, denote the resulting integration points and weights, respectively, where $U=7^5=16{,}807$ for $K=2$ and $U=8^5=32{,}768$ for $K\in\{3,4\}$, i.e., seven and eight points, respectively, are used per dimension over the four Gauss--Hermite dimensions and the one generalized Gauss--Laguerre dimension. The weight $\rho_u$ at each point is the product of the four normalized Gauss--Hermite weights and the normalized generalized Gauss--Laguerre weight. Substituting $\bm{v}=\bm{v}_u$ and $G[n-1]/\sigma^2=\|\bm{v}_u\|^2+W_u$ into the conditional mean and variance in \eqref{eq:block_est_mean} and \eqref{eq:block_est_var} gives $\bm{\mu}_u=\hat{\beta}\sqrt{\xi}\|\bm{x}\|\bm{v}_u/(\|\bm{v}_u\|^2+W_u)$ and $\varsigma_u^2=\hat{\beta}^2/(\|\bm{v}_u\|^2+W_u)$.
Let $p_{i,u}(\hat{x}_i)$ denote the product of the conditional PAM detection probabilities for the real and imaginary components of $\hat{x}_i$, evaluated using the $i$th entry of $\bm{\mu}_u$ and $\varsigma_u^2$ in \eqref{eq:pam_det_prob}. Based on the quadrature rule \cite{KeKiNa18}, \eqref{eq:symbol_det_prob} is approximated by $\sum_{u=1}^{U}\rho_u p_{i,u}(\hat{x}_i)$. Since the two symbol estimates are independent for given $\bm{\mu}_u$ and $\varsigma_u^2$ by \eqref{eq:block_est_dist}, \eqref{eq:block_det_prob} is approximated as
\beq \label{eq:block_det_quad}
    \Pr\!\left(\hat{\bm{x}}[n]=\hat{\bm{x}}\mid\bm{x},\beta,\hat{\beta},\xi\right)\simeq\sum_{u=1}^{U}\rho_u\prod_{i=1}^{2}p_{i,u}(\hat{x}_i).
\eeq

To average over the received SNRs in \eqref{eq:ser_imp} for $0<\eta<1$, the first-order Markov property of the received SNRs is used to factor the joint PDF in \eqref{eq:rx_snr_joint_pdf} as
\beqi \label{eq:snr_pdf_factor}
    &&f_{\xi[1],\ldots,\xi[n]}(\xi_1,\ldots,\xi_n;\zeta) \nonum\\
    &&\quad=f_{\xi[1]}(\xi_1;\zeta)\prod_{m=1}^{n-1}f_{\xi[m+1]\mid\xi[m]}(\xi_{m+1}\mid\xi_m;\zeta).
\eeqi
The marginal PDF is $f_{\xi[m]}(x;\zeta)=x^{K-1}e^{-x/\zeta}/(\Gamma(K)\zeta^K)$. The conditional PDF $f_{\xi[m+1]\mid\xi[m]}(y\mid x;\zeta)$ is obtained by dividing the joint PDF $f_{\xi[m],\xi[m+1]}(x,y;\zeta)$ in \eqref{eq:rx_snr_joint_pdf} for $n=2$ by $f_{\xi[m]}(x;\zeta)$.

Using \eqref{eq:snr_pdf_factor}, the SER in \eqref{eq:ser_imp} is calculated recursively from the $N$th block to the first data block ($n=1$) \cite{Re18}. Let $[\bm{g}_m(\xi)]_{(\beta,\hat{\beta})}$ denote the expected sum of the conditional symbol error probabilities from the $m$th block to the $N$th block given the feedback state $(\beta,\hat{\beta})$ at the input of block $m$ and $\xi[m]=\xi$. The entries of $\bm{g}_m(\xi)\in\mathbb{R}^{L\times1}$ follow the same ordering as $\bm{p}(\xi)$. At the $N$th block, $\bm{g}_N(\xi)=\bm{p}(\xi)$. For $m=N-1,\ldots,1$, averaging $\bm{g}_{m+1}$ over the next received SNR and feedback state yields
\beq \label{eq:ser_recursion}
    \bm{g}_m(\xi)=\bm{p}(\xi)+\bm{T}(\xi)\int_0^\infty\bm{g}_{m+1}(x)f_{\xi[m+1]\mid\xi[m]}(x\mid\xi;\zeta)\,dx.
\eeq
For the initial feedback state with $\bm{\pi}[0]$, averaging over the first received SNR and dividing by $N$ yields
\beq \label{eq:ser_init_avg}
    P(\zeta)=\frac{1}{N}\bm{\pi}^T[0]\int_0^\infty\bm{g}_1(\xi)f_{\xi[1]}(\xi;\zeta)\,d\xi.
\eeq

Gauss--Legendre quadrature \cite{KeKiNa18} is applied to the conditional SNR integral in \eqref{eq:ser_recursion} with $t=(\sqrt{x}-\eta^2\sqrt{\xi})/\sqrt{\delta_\zeta}$ and to the marginal SNR integrals in \eqref{eq:ser_init_avg} and \eqref{eq:ser_perf} with $t=\ln x$, using $J=17{,}040$ SNR points $x_j$ and weights $w_j$ in total. In \eqref{eq:ser_recursion}, the integral is replaced with $\sum_{j=1}^{J}w_j\bm{g}_{m+1}(x_j)f_{\xi[m+1]\mid\xi[m]}(x_j\mid\xi;\zeta)$, where $\bm{g}_{m+1}(x_j)$ is obtained by interpolation when $x_j$ lies between the SNR points at which $\bm{g}_{m+1}$ was calculated \cite{Re18}. The approximate SER with perfect DF is obtained in the same manner by replacing $\bm{\pi}^T[0]\bm{g}_1(\xi)$ in \eqref{eq:ser_init_avg} with $\psi(\xi)$.

\section{Derivation of SER Bounds in \eqref{eq:ser_snr_bounds}} \label{app:ser_bounds}
\setcounter{equation}{0}
Counting only symbol errors in the first data block gives the lower bound $P(\zeta)\ge\frac{1}{N}\mathbb{E}\{[\bm{p}(\xi[1])]_{(\sqrt{2},\sqrt{2})}\}$, where the expectation is taken over $\xi[1]$ with the Gamma PDF $\xi^{K-1}e^{-\xi/\zeta}/((K-1)!\,\zeta^K)$. For $\zeta\ge1$, the factor $e^{-\xi/\zeta}$ is lower-bounded by $e^{-\xi}$, giving the lower bound
\beq \label{eq:ser_lower_bound}
    P(\zeta) \ge C_{\rm low}\zeta^{-K},
\eeq
where $C_{\rm low}$ is written as
\beq \label{eq:ser_lb_const}
    C_{\rm low}\triangleq\frac{1}{N(K-1)!}\int_0^\infty
    [\bm{p}(\xi)]_{(\sqrt{2},\sqrt{2})}\xi^{K-1}e^{-\xi}\,d\xi.
\eeq
Here, $C_{\rm low}$ is positive and finite. Since $0<[\bm{p}(\xi)]_{(\sqrt{2},\sqrt{2})}<1$ for $\xi>0$, the integrand in \eqref{eq:ser_lb_const} is positive and upper-bounded by $\xi^{K-1}e^{-\xi}$, whose integral is $(K-1)!$. Therefore, $0<C_{\rm low}<1/N$.

For the derivation of the upper bound, the DF RX and the RX with perfect DF are assumed to observe the same realizations of the data symbols, channels, and noise. Under this coupling, let $\mathcal{F}_n$ denote the event that the first symbol error with imperfect DF occurs in the $n$th data block. Let $\mathcal{G}_n$ denote the event that at least one symbol in the $n$th data block is incorrectly detected with perfect DF. The events $\mathcal{F}_1,\ldots,\mathcal{F}_N$ are mutually exclusive, and their union is the frame error event. Because the frame error rate provides an upper bound on $P(\zeta)$ \cite{GrTs09}, the SER $P(\zeta)$ is upper-bounded by $\sum_{n=1}^{N}\Pr(\mathcal{F}_n)$.

On $\mathcal{F}_n$, all symbol decisions in the first $n-1$ data blocks are correct and $\hat{\beta}[n-1]=\beta[n-1]$. Therefore, the perfect and imperfect DF cases produce the same decisions for the $n$th data block, resulting in  $\mathcal{F}_n\subseteq\mathcal{G}_n$. Applying the union bound to the two symbol error events with perfect DF shows that $\Pr(\mathcal{G}_n)$  is less than or equal to twice the average symbol error probability of the $n$th data block, and summing $\Pr(\mathcal{G}_n)$ over $n$ gives the upper bound $2NP_{\rm perf}(\zeta)$ of $\sum_{n=1}^{N}\Pr(\mathcal{G}_n)$. Therefore, we obtain the following inequalities:
\beq \label{eq:ser_first_err_ub}
    P(\zeta)\le\sum_{n=1}^{N}\Pr(\mathcal{F}_n) \le \sum_{n=1}^{N}\Pr(\mathcal{G}_n) \le 2NP_{\rm perf}(\zeta).
\eeq

To obtain an upper bound for $P_{\rm perf}(\zeta)$, the estimation error is first bounded for given $\bm{x}$, $\beta$, and $\bm{h}$ as defined in \secref{ssec:SER_analysis}. For perfect DF, setting $\hat{\beta}=\beta$ in \eqref{eq:block_est_split} and \eqref{eq:block_est_mean} yields $\tilde{\bm{x}}[n]-\bm{x}= \bm{R}_e^H[n-1](\beta\bm{z}[n]-\bm{Z}_e[n-1]\bm{x})/G[n-1]$.
Since $\bm{R}_e^H[n-1]\bm{R}_e[n-1]=G[n-1]\bm{I}_2$, the estimation error satisfies $\|\tilde{\bm{x}}[n]-\bm{x}\|\leq\|\beta\bm{z}[n]-\bm{Z}_e[n-1]\bm{x}\|/\sqrt{G[n-1]}$. From \eqref{eq:eff_chan_noise}, $\bm{Z}_e^H[n-1]\bm{Z}_e[n-1]=\|\bm{z}[n-1]\|^2\bm{I}_2$, giving $\|\bm{Z}_e[n-1]\bm{x}\|=\|\bm{z}[n-1]\|\|\bm{x}\|$. Therefore, by the triangle inequality, we obtain
\beq \label{eq:est_error_bound}
    \|\tilde{\bm{x}}[n]-\bm{x}\| \le \frac{\beta\|\bm{z}[n]\|+\|\bm{z}[n-1]\|\|\bm{x}\|}
    {\sqrt{G[n-1]}}.
\eeq

The denominator in \eqref{eq:est_error_bound} is the norm of the first column of $\bm{R}_e[n-1]$. Under \eqref{eq:quasi_static}, its signal component has norm $\beta\|\bm{h}\|$ and its noise component has norm $\|\bm{z}[n-1]\|$. Applying the reverse triangle inequality to the sum of these two components gives the following lower bound on the denominator:
\beq \label{eq:ref_norm_lb}
    \sqrt{G[n-1]} \ge \beta\|\bm{h}\|-\|\bm{z}[n-1]\|.
\eeq
Let $\beta_{\min}$ and $\beta_{\max}$ denote the smallest and largest elements of $\mathcal{B}^M$, respectively. Since $\|\bm{x}\|\in\mathcal{B}^M$, both $\beta$ and $\|\bm{x}\|$ are less than or equal to $\beta_{\max}$. With $\epsilon\triangleq a_M\beta_{\min}/(4\beta_{\max}+a_M)$, the denominator in \eqref{eq:est_error_bound} is positive for $\|\bm{z}[n-1]\|\le\epsilon\|\bm{h}\|$ and $\xi>0$. If $\|\bm{z}[n-1]\|\le\epsilon\|\bm{h}\|$ and $\|\bm{z}[n]\|\le\epsilon\|\bm{h}\|$, combining \eqref{eq:est_error_bound} and \eqref{eq:ref_norm_lb} yields
\beq \label{eq:est_error_margin}
    \|\tilde{\bm{x}}[n]-\bm{x}\| \le \frac{2\beta_{\max}\epsilon}{\beta_{\min}-\epsilon} = \frac{a_M}{2}.
\eeq
By \eqref{eq:est_error_margin}, the conditional probability of correctly detecting both symbols is one under the conditions $\|\bm{z}[n-1]\|\le\epsilon\|\bm{h}\|$ and $\|\bm{z}[n]\|\le\epsilon\|\bm{h}\|$. Therefore, a symbol error with perfect DF requires at least one of the two noise norms to exceed $\epsilon\|\bm{h}\|$.

For $j\in\{n-1,n\}$, the normalized noise energy $Y_j\triangleq\|\bm{z}[j]\|^2/\sigma^2$ is the sum of $2K$ independent unit-mean exponential random variables and follows $\mathrm{Gamma}(2K,1)$. Its exponential moment is $\mathbb{E}\{e^{Y_j/2}\}=\frac{1}{(2K-1)!}\int_0^\infty y^{2K-1}e^{-y/2}\,dy =2^{2K}$ \cite{PrVa04}. Using Markov's inequality for $e^{Y_j/2}$ gives $\Pr(Y_j>\epsilon^2\xi) \le e^{-\epsilon^2\xi/2}\mathbb{E}\{e^{Y_j/2}\} = 2^{2K}e^{-\kappa\xi}$, where $\kappa\triangleq\epsilon^2/2$. Applying the union bound to the two noise events provides the upper bound for the conditional symbol error probability as
\beq \label{eq:symbol_error_bound}
    \Pr(\hat{x}_i[n]\ne x_i\mid\bm{x},\beta,\beta,\xi) \le 2^{2K+1} e^{-\kappa\xi}.
\eeq
Averaging \eqref{eq:symbol_error_bound} over the transmitted blocks and the two symbols as in \eqref{eq:state_ser} yields $[\bm{p}(\xi)]_{(\beta,\beta)}\le 2^{2K+1}e^{-\kappa\xi}$. Substituting this into \eqref{eq:ser_sum_perf} gives $\psi(\xi)\le 2^{2K+1}Ne^{-\kappa\xi}$ because $\sum_{\beta\in\mathcal{B}^M}p_{\mathcal{B}}^M[\beta]=1$. Using this bound in \eqref{eq:ser_perf} yields
\beqi \label{eq:ser_ub_perf}
    P_{\rm perf}(\zeta) &~\le~& \frac{2^{2K+1}\zeta^{-K}}{(K-1)!}\int_0^\infty \xi^{K-1}e^{-(\kappa+1/\zeta)\xi}\,d\xi\nonum\\
    &\overset{(a)}{=}& \frac{2^{2K+1}}{(1+\kappa\zeta)^K} \le  \frac{2^{2K+1}}{\kappa^K}\zeta^{-K},
\eeqi
where $(a)$ stems from substituting $t=(\kappa+1/\zeta)\xi$ and using $\int_0^\infty t^{K-1}e^{-t}\,dt=\Gamma(K)=(K-1)!$. Combining \eqref{eq:ser_first_err_ub} and \eqref{eq:ser_ub_perf} gives the upper bound
\beq \label{eq:ser_ub_imp}
    P(\zeta)\le 2NP_{\rm perf}(\zeta)\le C_{\rm up}\zeta^{-K},
\eeq
where $C_{\rm up}\triangleq\frac{2^{2K+2}N}{\kappa^K}$. Combining  \eqref{eq:ser_lower_bound} and \eqref{eq:ser_ub_imp} yields \eqref{eq:ser_snr_bounds}.

\section{Derivation of Block Error Probabilities for Mean Error Burst Length} \label{app:mean_burst_length}
\setcounter{equation}{0}
A block error occurs when $\hat{\bm{x}}\ne\bm{x}$. Averaging the complement of $\Pr\!\left(\hat{\bm{x}}[n]=\bm{x} \,\middle|\, \bm{x},\beta,\hat{\beta},\xi\right)$ in \eqref{eq:block_det_prob} over the $M^2$ transmitted blocks gives
\beq \label{eq:pb_state}
    \!\!\!\![\bm{p}_{\rm B}(\xi)]_{(\beta,\hat{\beta})} = \frac{1}{M^2}\sum_{\bm{x}}\left[1\!-\!\Pr\!\left(\hat{\bm{x}}[n]\!=\!\bm{x} \,\middle|\, \bm{x},\beta,\hat{\beta},\xi\right)\right].
\eeq
The joint probability of a block error and a transition to $(\beta',\hat{\beta}')$ is obtained by restricting the detected blocks in \eqref{eq:state_transition} to $\hat{\bm{x}}\ne\bm{x}$ as
\beqi \label{eq:tb_state}
    &&[\bm{T}_{\rm B}(\xi)]_{(\beta,\hat{\beta}),(\beta',\hat{\beta}')} \nonum\\
    && \qquad=\frac{1}{M^2}\sum_{\|\bm{x}\|=\beta'} \sum_{\substack{\|\hat{\bm{x}}\|=\hat{\beta}' \\ \hat{\bm{x}}\ne\bm{x}}}
    \Pr\!\left(\hat{\bm{x}}[n]=\hat{\bm{x}} \,\middle|\, \bm{x},\beta,\hat{\beta},\xi\right).~~~~
\eeqi
With $\bm{p}_{\rm B}(\xi)$ and $\bm{T}_{\rm B}(\xi)$ given by \eqref{eq:pb_state} and \eqref{eq:tb_state}, respectively, substituting \eqref{eq:state_recursion} into \eqref{eq:ab_prob} yields
\beqi \label{eq:ab_int}
    a_n(\zeta)&=&\int_0^\infty\cdots\int_0^\infty
    \bm{\pi}^T[0]\left[\prod_{m=1}^{n-1}\bm{T}(\xi_m)\right]\bm{p}_{\rm B}(\xi_n)\nonum\\
    &&\quad\times f_{\xi[1],\ldots,\xi[n]}(\xi_1,\ldots,\xi_n;\zeta)
    \,d\xi_1\cdots d\xi_n,\inum\\
    b_n(\zeta)&=&\int_0^\infty\cdots\int_0^\infty
    \bm{\pi}^T[0]\left[\prod_{m=1}^{n-1}\bm{T}(\xi_m)\right]\bm{T}_{\rm B}(\xi_n)\bm{p}_{\rm B}(\xi_{n+1})\nonum\\
    &&\quad\times f_{\xi[1],\ldots,\xi[n+1]}(\xi_1,\ldots,\xi_{n+1};\zeta)
    \,d\xi_1\cdots d\xi_{n+1}, \nonum\\ \inum
\eeqi
where the matrix product equals $\bm{I}_L$ for $n=1$ and the joint PDF is given by \eqref{eq:rx_snr_joint_pdf} for two or more received SNRs when $0<\eta<1$.

With perfect DF, the feedback state is $(\beta,\beta)$, and $\bm{p}_{\rm B}(\xi)$, $\bm{\pi}[n]$, and $\bm{T}_{\rm B}(\xi)$ are replaced with their $\sqrt{L}$-dimensional counterparts indexed by $\beta$, i.e., $[\bm{p}_{{\rm B},{\rm perf}}(\xi)]_\beta=[\bm{p}_{\rm B}(\xi)]_{(\beta,\beta)}$, $[\bm{\pi}_{\rm perf}[n]]_\beta=p_{\mathcal{B}}^M[\beta]$ for $n\ge1$ with $\bm{\pi}_{\rm perf}[0]$ having a unit entry at $\beta=\sqrt{2}$, and $[\bm{T}_{{\rm B},{\rm perf}}(\xi)]_{\beta,\beta'}=\sum_{\hat{\beta}'\in\mathcal{B}^M}[\bm{T}_{\rm B}(\xi)]_{(\beta,\beta),(\beta',\hat{\beta}')}$, which is the joint probability that the $n$th data block is erroneous and $\beta[n]=\beta'$ for given $\beta[n-1]=\beta$ and $\xi[n]=\xi$. Substituting these counterparts into \eqref{eq:ab_int} yields
\beqi \label{eq:ab_perf}
    a_{n,{\rm perf}}(\zeta)&=&\bm{\pi}_{\rm perf}^T[n\!-\!1]\!\!\int_0^\infty \!\!\!\!\!\bm{p}_{{\rm B},{\rm perf}}(\xi_n) f_{\xi[n]}(\xi_n;\zeta)\,d\xi_n,~~~~~~~\inum\\
    b_{n,{\rm perf}}(\zeta)&=&\bm{\pi}_{\rm perf}^T[n\!-\!1]\!\!\int_0^\infty\int_0^\infty \!\!\!\!\bm{T}_{{\rm B},{\rm perf}}(\xi_n)\bm{p}_{{\rm B},{\rm perf}}(\xi_{n+1})\nonum\\
    &&\quad\times f_{\xi[n],\xi[n+1]}(\xi_n,\xi_{n+1};\zeta)\,d\xi_n\,d\xi_{n+1}. \inum
\eeqi
Applying the same relation in \eqref{eq:burst_len_imp} yields the mean error burst length with perfect DF as
\beq \label{eq:burst_len_perf}
    \mu_{N,{\rm perf}}(\zeta) = \frac{\sum_{n=1}^{N}a_{n,{\rm perf}}(\zeta)}{\sum_{n=1}^{N}a_{n,{\rm perf}}(\zeta)-\sum_{n=1}^{N-1}b_{n,{\rm perf}}(\zeta)}.
\eeq

The integrals in \eqref{eq:ab_int} and \eqref{eq:ab_perf} are calculated by the numerical quadrature in
\appxref{app:ser_calculation}.

\bibliographystyle{IEEEtran}
\bibliography{IEEEabrv, DSTLC_QAM}

\end{document}